\documentclass[aps,pra,superscriptaddress,nobalancelastpage,twocolumn, 10pt,table]{revtex4-2}

\usepackage{graphicx}% Include figure files
\usepackage{dcolumn}% Align table columns on decimal point
\usepackage{bm}% bold math
\usepackage[utf8]{inputenc}
\usepackage[T1]{fontenc}
\usepackage{mathptmx}
\usepackage{etoolbox}
\usepackage{xcolor}

\usepackage{upgreek}
\usepackage{booktabs}
\usepackage{placeins}
\usepackage{braket}
\usepackage[colorlinks=true,linkcolor=blue,citecolor=blue,urlcolor=blue]{hyperref}
\newcommand{\nocontentsline}[3]{}
\newcommand\stoptoc{%
   \let\origcontentsline\addcontentsline
   \let\addcontentsline\nocontentsline
}
\newcommand\resumetoc{%
   \let\addcontentsline\origcontentsline
}

\makeatletter
\def\@email#1#2{%
 \endgroup
 \patchcmd{\titleblock@produce}
  {\frontmatter@RRAPformat}
  {\frontmatter@RRAPformat{\produce@RRAP{*#1\href{mailto:#2}{#2}}}\frontmatter@RRAPformat}
  {}{}
}%
\makeatother

\makeatletter
\def\l@f@section{%
  \addpenalty{\@secpenalty}%
  \addvspace{0.3em}%   space above each section (revtex default: 1.0em)
  \bfseries%           bold section titles
}
\def\toc@@font{\small}% smaller TOC text (optional)
\makeatother

\begin{document}
%\preprint{AIP/123-QED}

\title{Progress in Electrically Driven Quantum Dot Photon Sources}

\author         {Nicolas Schwaller}
\affiliation{Institute of Science Tokyo, 2-12-1 Ookayama, Meguro-ku, Tokyo 152-8550, Japan}

\author         {Max Meunier}
\affiliation{Department of Electrical and Computer Engineering, University of California, Santa Barbara, CA 93106, USA\looseness=-1}

\author         {Sahil D.\ Patel
}
\affiliation{Department of Electrical and Computer Engineering, University of California, Santa Barbara, CA 93106, USA\looseness=-1}

\author         {Nicholas Lewis
}
\affiliation{Department of Electrical and Computer Engineering, University of California, Santa Barbara, CA 93106, USA\looseness=-1}

\author         {Sean Doan}
\affiliation{Department of Physics, University of California, Santa Barbara, CA 93106, USA}

\author         {Tomohiro Kitamura}
\affiliation{Institute of Science Tokyo, 2-12-1 Ookayama, Meguro-ku, Tokyo 152-8550, Japan}

\author{Christopher L.\ Smallwood}
\affiliation{Department of Physics and Astronomy, San Jos\'e State University, San Jos\'e, CA 95192, USA\looseness=-1}

\author         {Galan Moody}
\affiliation{Department of Electrical and Computer Engineering, University of California, Santa Barbara, CA 93106, USA\looseness=-1}

\author         {Shigeru Nakagawa}
\affiliation{Institute of Science Tokyo, 2-12-1 Ookayama, Meguro-ku, Tokyo 152-8550, Japan}
\affiliation{Institute of Integrated Research, Institute of Science Tokyo, 2-12-1 Ookayama, Meguro-ku, Tokyo 152-8550, Japan\looseness=-1}

\date{\today}
\begin{abstract}

Electrically driven semiconductor quantum dots are promising sources of nonclassical light, combining scalability, compactness, and on-chip integrability through carrier injection rather than optical excitation. However, electrical operation also introduces fundamental practical challenges that have to date not fully been overcome. In this review, we trace the development of electrically driven quantum dot-based single-photon sources from early %Coulomb-blockade resonant tunneling
proposals to modern cavity-enhanced p-i-n diode architectures. Along the way, we discuss key strategies for improving source performance regarding efficiency, indistinguishability, quantum dot isolation, telecom-wavelength emission and elevated-temperature operation, as well as entanglement generation. We also compare electrical sources with state-of-the-art optically driven devices and outline the remaining challenges that must be overcome to realize competitive electrically triggered quantum dot single-photon sources.

\end{abstract}
\maketitle

\tableofcontents

\section{Introduction}

Photonic quantum technologies like linear optical quantum computing\,\cite{Knill2001} and quantum key distribution\,\cite{BENNETT20147} fundamentally rely on the availability of single photons\,\cite{obrien2007}. Single-photon emission can be approximated by reducing the intensity of coherent laser pulses to very low values, until the statistical suppression of multiphoton events\,\cite{Acin2004}. Alternatively, single photons can be obtained from nonlinear photon pair sources based on spontaneous parametric down-conversion or four-wave mixing\,\cite{Caspani2017}. Ultimately, however, weak laser pulses and photon pair sources are both probabilistic technologies in nature, relying on heralding
and post-selection protocols to prepare on-demand single photons suitable for applications\,\cite{Alexander2025}. The intrinsic randomness of such processes is in turn a severe bottleneck for scalability, as multiplexing probabilistic sources requires an exponentially increasing overhead of resources to circumvent low generation efficiencies and increased probability of multi-photon generation\,\cite{eisman2011}.

To address the problem, there has arisen great interest over the years in constructing single-photon sources (SPSs) directly from the ground up; that is, developing deterministic sources that emit exactly one photon per trigger pulse with near-unity indistinguishability and high brightness\,\cite{Aharonovich2016}. Among other candidate emitters such as trapped ions or color centers, epitaxially grown semiconductor quantum dots (QDs) %, particularly InGaAs/GaAs systems,
have emerged as a premier material platform in this quest as they satisfy the combined requirements of high-speed emission, near-unity indistinguishability, and seamless microcavity integration\,\cite{Senellart2017,Arakawa2020}. The best performance of these deterministic sources is reached by using a laser pulse to excite an electron in the QD under resonant excitation, which then emits a photon while decaying. QDs triggered in that way exhibit exceptional metrics, achieving a multiphoton emission probability below 0.01\% (i.e.\ $g^{(2)}(0)$ < $10^{-4}$)\,\cite{Schweickert2018} and a photon indistinguishability exceeding 99\%\,\cite{Somaschi2016}. 
Other optically driven schemes, such as longitudinal acoustic phonon-assisted excitation, have achieved similar performance\,\cite{Thomas2021}.

In spite of their advantages, optically driven QDs face significant architectural hurdles for large-scale practical integration. Indeed, both resonant or quasi-resonant optical pumping require bulky, expensive external tunable lasers, and even the advances in integrated on-chip lasers\,\cite{tran2022extending, castro2025integrated, xiang2021high} do not eliminate the need for complex filtering techniques such as cross-polarization\,\cite{Ding2025,wang2019towards} or modal\,\cite{uppu2020chip} filtering to separate the pump photons from the generated single photons, introducing added requirements in mode control and fabrication tolerance that ultimately complicate dense photonic integration.
\begin{figure*}[t]\centering
%\vspace{-2.5cm}
\includegraphics[width=0.9\linewidth]{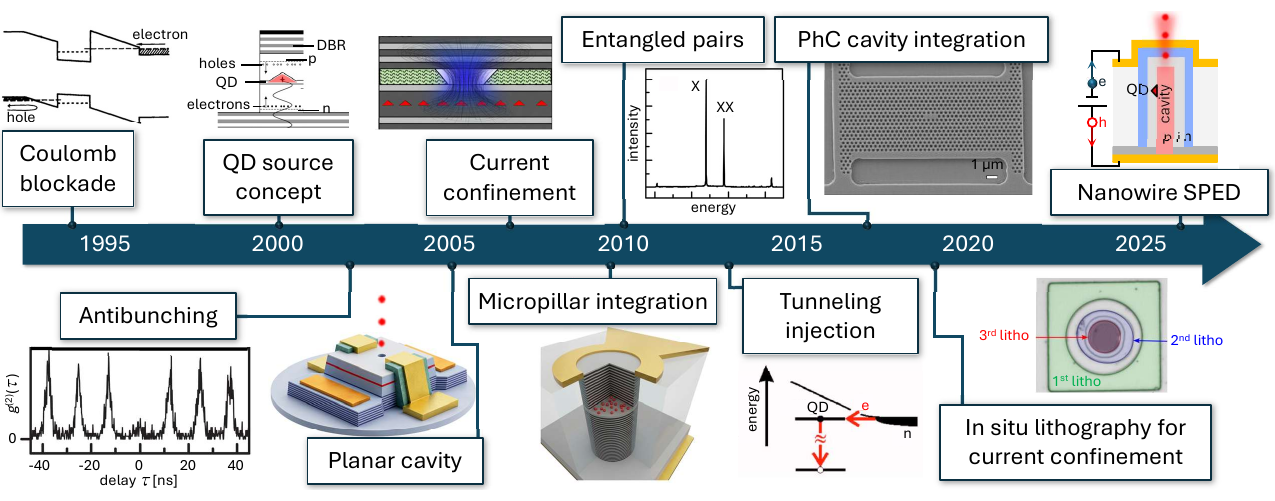}
%\vspace{-2.2cm}
\caption{\textbf{Three decades of advances in electrically triggered single-photon emission from QDs embedded in p-i-n junctions.} First concept (Refs.\,\onlinecite{Imamoglu1992,Imamoglu1994}), foundational proposal based on QDs (Ref.\,\onlinecite{Benson2000}); proof of principle (Ref.\,\onlinecite{Yuan2002}); integration with planar microcavities (Ref.\,\onlinecite{Bennett2005}); current and lateral optical confinement (Ref.\,\onlinecite{Ellis2007}); micropillar integration (Refs.\,\onlinecite{Heindel2010, Schlehahn2016}); generation of entangled photon pairs (Refs.\,\onlinecite{Salter2010, Stevenson2012, Zhang2015, Chung2016,Muller2018,Ha2019}); resonant tunneling injection (Ref.\,\onlinecite{Conterio2013}); integration with photonic crystal (PhC) cavities (Ref.\,\onlinecite{Petruzzella2017}); in situ lithography of current-confining structures around a QD (Ref.\,\onlinecite{Sartison2019}); nanowire single photon emitting diode (SPED) with p-i-n core-shell (Ref.\,\onlinecite{Huang2026}). The ten first figures (in chronological order) are reproduced with permission from 
Imamoğlu \emph{et al.}, Phys. Rev. Lett. \textbf{72}, 210 (1994).
Copyright 1994 The American Physical Society; 
Benson \emph{et al.}, Phys. Rev. Lett. \textbf{84}, 2513 (2000).
Copyright 2000 The American Physical Society;
Yuan \emph{et al.}, Science \textbf{295}, 102 (2002).
Copyright 2002 The American Association for the Advancement of Science;
Ward \emph{et al.}, Appl. Phys. Lett. \textbf{90}, 063512 (2007).
Copyright 2007 AIP;
Ellis \emph{et al.}, Appl. Phys. Lett. \textbf{90}, 233514 (2007).
Copyright 2007 AIP;
Heindel \emph{et al.}, Appl. Phys. Lett. \textbf{96}, 011107 (2010).
Copyright 2010 AIP;
Stevenson \emph{et al.}, Phys. Rev. Lett. \textbf{108}, 040503 (2012).
Copyright 2012 The American Physical Society;
Turyanska \emph{et al.}, Appl. Phys. Lett. \textbf{89}, 092106 (2006).
Copyright 2006 AIP;
Petruzzella \emph{et al.}, Appl. Phys. Lett. \textbf{111}, 251101 (2017).
Copyright 2017 AIP;
Sartison \emph{et al.}, Appl. Phys. Lett. \textbf{114}, 222101 (2019).
Copyright 2019 AIP.}
\label{fig:timeline}
\end{figure*}

An attractive alternative to optically driven single-photon sources is the prospect of constructing and utilizing \textit{electrically} driven sources. These devices inject carriers by means of a p-i-n diode structure, eliminating the need for optical pumps and external filtering allowing compact on-chip excitation. The development of electrically driven QD devices for single-photon generation has continuously progressed over the past years. Largely this has occurred in the shadow of optically driven approaches which have historically delivered higher-quality metrics. Following an appropriate set of breakthroughs, however, that paradigm could change, and in this scope, this review offers a comprehensive summary of the history and prospects for the electrically driven QD-emitter field. The manuscript provides an update, in this respect, on the 2006 review of Bennett\,\emph{et al.}\,\cite{Bennett2006}, integrating the developments and achievements that emerged during the last two decades, as illustrated in \hyperref[fig:timeline]{Fig.\,\ref*{fig:timeline}}. 

This review is structured around the core performance metrics of single-photon sources and the diverse technological approaches pursued to improve them. Ultimately, we outline promising pathways to bridge the persistent performance gap between state-of-the-art electrical and optical sources. After introducing the early emergence of electrically driven sources in \hyperref[sect:genesis]{Section \ref*{sect:genesis}}, this paper traces the subsequent experimental efforts to optimize their fundamental properties. \hyperref[sect:efficiency]{Section \ref*{sect:efficiency}} examines the progress in improving source efficiency, a critical prerequisite for achieving high data rates and scaling quantum networks. \hyperref[sect:indistinguishability]{Section \ref*{sect:indistinguishability}} focuses on photon indistinguishability, which is essential for enabling interference, phenomena at the heart of linear optical quantum computing. \hyperref[sect:QD_isolation]{Section \ref*{sect:QD_isolation}} addresses QD isolation, a necessary step to guarantee pure single-emitter behavior and minimize background noise. Furthermore, \hyperref[sect:wavelength]{Section \ref*{sect:wavelength}} covers the tuning of emission wavelength and shift toward telecommunication bands, an imperative for low-loss, long-distance transmission over standard fiber infrastructure. \hyperref[sect:temperature]{Section \ref*{sect:temperature}} reviews advances in high-temperature operation, which is useful for reducing cryogenic overhead, while \hyperref[sect:entanglement]{Section \ref*{sect:entanglement}} presents achievements regarding entangled pair generation, a fundamental resource for quantum computing and advanced quantum communication protocols. Finally, \hyperref[sect:discussion]{Section \ref*{sect:discussion}} provides a comparative analysis between electrical and state-of-the-art optically triggered photon sources, discusses the remaining performance bottlenecks, and identifies promising avenues for future investigation. We end with concluding remarks in \hyperref[sect:conclusion]{Section \ref*{sect:conclusion}}.
%\FloatBarrier
\section{Concept and First Realization} % This section tells the history of the electrically-driven QD photon sources.
\label{sect:genesis}

The conceptual foundations of electrically driven QD-based single-photon sources were established in the 1990s. In 1992, Imamoğlu and Yamamoto proposed that electrons tunneling through a p-i-n junction (not yet incorporating QDs, but rather utilizing a quantum well (QW) in the central intrinsic region) could lead to single-photon emission with deterministic timing\,\cite{Imamoglu1992}. The authors highlighted the possibility of operating the source by driving the junction in two different modes\,---\,constant current and constant voltage\,---\,both analyzed numerically. Under constant current, the device outputs single photons at deterministic times, but the implementation of this turns out to be extremely challenging. Under constant voltage, by contrast, the device produces a stochastic stream of photons but is ultimately easier to implement.

\begin{figure}[t]
  \centering
\includegraphics[width=0.9\linewidth]{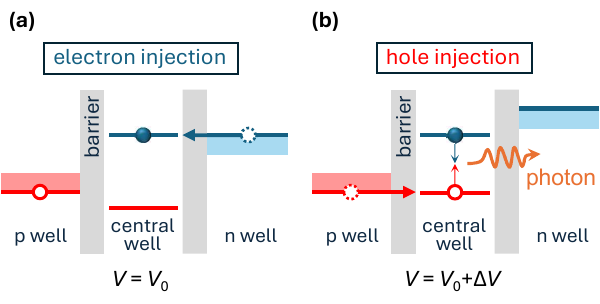}
\vspace{-0.1cm}
\caption{\textbf{Single-photon turnstile based on a quantum well. (a)}\,When $V=V_0$, an electron tunnels from the n-side QW into the central QW, and the increased Coulomb repulsive interaction between electrons prohibits subsequent electron tunneling, while hole tunneling remains off-resonant. In the second half of the cycle \textbf{(b)}, $V=V_0 + \Delta V$, a single hole is allowed to tunnel, further hole tunneling is prohibited while the electron tunneling remains off-resonant, and the electron-hole pair recombines emitting a photon.}
\label{fig:Kim1999}
\vspace{-0.1cm}
\end{figure}

Two years later, the same authors refined their ideas by proposing a single-photon ``turnstile'' device based on an alternating current (AC) voltage source that married the advantages of the constant-voltage implementation with predictable and deterministic injection times\,\cite{Imamoglu1994}. Experimentalists got to work on the project in short order, and eventually developed an experimental realization of the concept\,\cite{Kim1998,Kim1999}.
The basic turnstile idea is as follows:\ a periodic voltage is used to temporally separate electron and hole tunneling events within a single cycle. A direct current (DC) voltage bias $V_0$ is set to align the energy level of the electron subband in the central QW with the Fermi level of the n-side QW, triggering the tunneling of one electron: \hyperref[fig:Kim1999]{Fig.\,\ref*{fig:Kim1999}}\,\textcolor{blue}{(a)}. Once the electron is present, the single-electron charging energy induces a shift of the subband energy, preventing any subsequent electron from tunneling until the system is reset. An AC voltage bias is superimposed to the DC bias, and the voltage shift $\Delta V$ moves the hole subband into resonant alignment with the Fermi level of the p-side QW. A single hole is then allowed to tunnel into the well to recombine with the previously injected electron, emitting one photon: \hyperref[fig:Kim1999]{Fig.\,\ref*{fig:Kim1999}}\,\textcolor{blue}{(b)}. By modulating the junction voltage between these two states, the mechanism locks the injection of electrons and holes to different halves of the square voltage signal cycle. Consequently, the device converts a periodic electrical drive into a regulated stream of single-photon emission events, with exactly one photon generated per modulation period.

%\addtocounter{figure}{1}
\begin{figure}[b]
\vspace{-0cm}
  \centering
\includegraphics[width=0.9\linewidth]{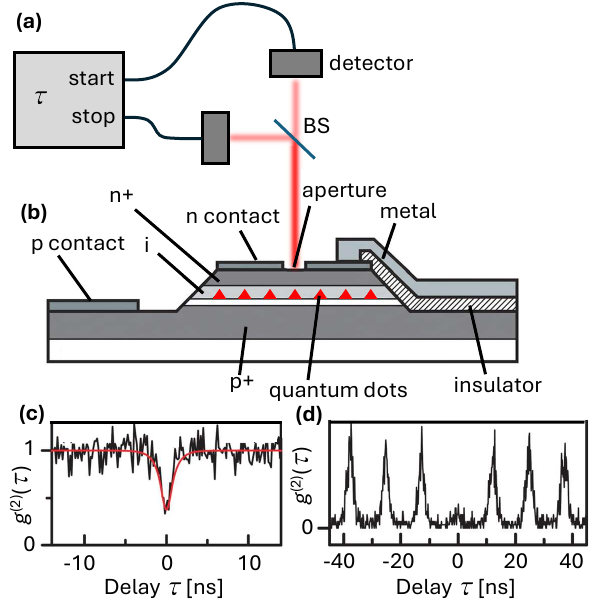}
  \vspace{-0cm}
  \caption{\textbf{First electrically driven single-photon experiment. (a)} To measure the single-photon purity, the optical path is split by a 50:50 beam splitter and single photon detectors record coincidence counts with a variable delay $\tau$. \textbf{(b)} Scheme of the device with QDs embedded in a GaAs p-i-n junction. \textbf{(c)} Second order correlation in DC operation and \textbf{(d)} pulsed drive. Adapted with permission from Yuan\,\emph{et al.}, Science \textbf{295}, 102 (2002)\,\cite{Yuan2002}. Copyright 2002 The American Association for the Advancement of Science.}
\label{fig:Yuan}
\end{figure}
%\addtocounter{figure}{1}
\begin{figure*}[t]\centering
%\vspace{-2.2cm}
\includegraphics[width=0.9\linewidth]{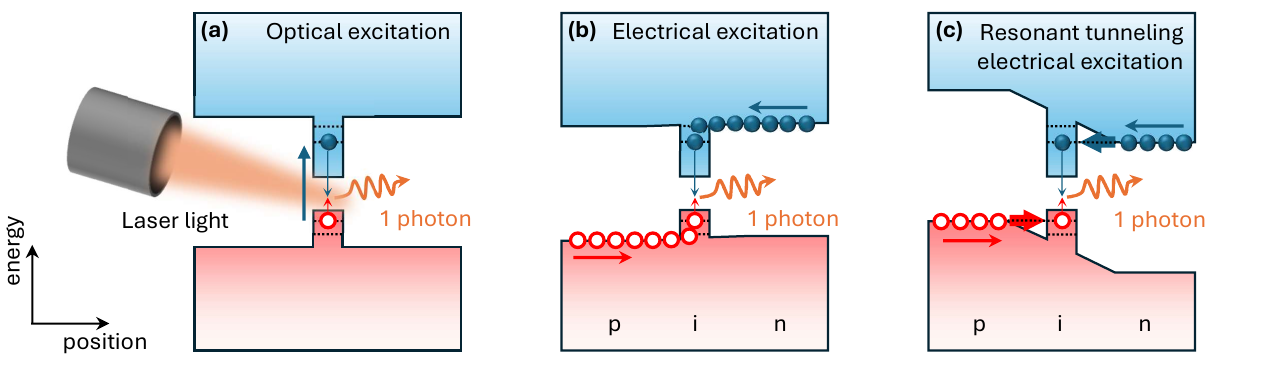}
\vspace{-0.0cm}
\caption{\textbf{Energy band diagrams for different excitation mechanisms of an exciton in a QD. (a)} Optical excitation: external light is used to excite an electron from the valence band to the conduction band. \textbf{(b)} Electrical excitation: applying a voltage bias flattens the p-i-n band structure and the carriers flow in the QD through the wetting layer states. \textbf{(c)} Resonant carrier injection: the bias is such that their energy is aligned to the dot energy level,  and the charge carriers tunnel through the potential barriers directly from the contacts into the dot.}
\label{fig:PNjunctions}
\vspace{-0.2cm}
\end{figure*}
%\addtocounter{figure}{-2}

Kim\,\emph{et al.} reported an experimental characterization of the device, demonstrating regulated carrier injection via simultaneous Coulomb blockade for electrons and holes\,\cite{Kim1998}. %The fabricated micropost structures had diameters between 0.2 and 1.0\,$\upmu$m, and the experiment was conducted at 4\,K.
At 4\,K, the researchers evidenced that photon emission events were temporally locked to the external driving pulses, proving the feasibility of using electrical modulation to generate regulated single-photon streams. A follow-up study demonstrated that at a temperature of approximately 50\,mK\,\cite{Kim1999}, the current ($I$) followed the quantized relation $I = nef$ (for $n=1,\,2,\,3$ depending on $V_0$), where $n$ is the number of electron-hole pairs injected into the central quantum well during each modulation cycle at frequency $f$, and $e$ the electron charge. This measurement implied that up to $n$ photons were being generated per cycle of the driving signal. However, the low optical coupling efficiency from the source to the detector hindered the direct observation of light with sub-Poissonian statistics. 
The authors measured the time delay between the rising edge of the modulation input and the photon detection events, which gave evidence that the Coulomb blockade effect restricted the number of injected holes to one.

The demonstrations of Kim\,\emph{et al.}\,\cite{Kim1998,Kim1999}, while promising, required extremely low temperatures in order to correctly function.
To circumvent this requirement, Benson\,\emph{et al.}\,\cite{Benson2000} proposed to use %(Fig.\,\ref{fig:BensonStructure})
a single QD as the active medium in place of the quantum well, as the stronger confinement of the QD results in large separations of energy levels. %separation between dot levels a concept which was already hinted at by previous papers, which argued that the  would allow operation at higher temperatures and without relaxation delays. 
%This proposal was in line with previous studies, based on a p-i-n junction, harnessing the Coulomb blockade for voltage-tuning of the electron and hole sub bands to inject carriers deterministically.
In addition to the exciton (electron-hole pair) producing a single photon, a device based on a QD includes the generation of entangled pairs by populating a biexciton state (two electrons and two holes)\,\cite{Shields2007}. With this proposal, the baseline concept of p-i-n junctions with embedded QDs for electrical single-photon and entangled pair sources was clearly established.

% 1-column figure for Yuan 2002
%\begin{figure}[t]
%  \centering
%  \includegraphics[width=0.9\linewidth]{Figures/YuanStruct.pdf}
%  \vspace{-4.0cm}
%  \caption{Electrically driven single-photon source using QDs embedded in a GaAs p-i-n junction. Reproduced with permission from Yuan\,\emph{et al.}, Science \textbf{295}, 102 (2002)\,\cite{Yuan2002}. Copyright by the American Association for the Advancement of Science (AAAS).}
%  \label{fig:YuanStructure}
%\end{figure}

% YUAN2002
In 2002, the landmark demonstration was carried out by Yuan\,\emph{et al.}\,\cite{Yuan2002}, who reported the experimental detection of single photons emitted by electrically driven QDs. The authors achieved this using self-assembled InAs QDs within the intrinsic region of a GaAs p-i-n diode, see \hyperref[fig:Yuan]{Fig.\,\ref*{fig:Yuan}}\,\textcolor{blue}{(b)}. %The emission from a single dot was isolated by an optical aperture,
At low injection current, the electroluminescence spectrum was dominated by a sharp line associated with single exciton recombination. As the current was increased, a second line due to the biexciton transition appeared. The intensity of the exciton line exhibited a linear dependence with the injection current, while the biexciton intensity increased quadratically, confirming that emission lines originated from the same QD. %The device enabled the first observation of antibunching in electrically generated single-photons. %The source purity quantifies the probability that an optical pulse contains one and only one photon. It is characterized by the second-order autocorrelation function at zero time delay, $g^{(2)}(0)$. The single-photon purity is then defined as $P = 1 - g^{(2)}(0)$. 
The authors performed photon antibunching experiments on their device using a Hanbury Brown and Twiss (HBT) setup that definitively proved the single-photon nature of the device output. In experiments of this kind, photons from the source are directed to a 50:50 beam splitter, with a single-photon detector at each output port, followed by a time-correlated counting module, as shown in \hyperref[fig:Yuan]{Fig.\,\ref*{fig:Yuan}}\,\textcolor{blue}{(a)}, to record the time delay $\tau$ between detection events at the two detectors to measure the coincidence histogram. Under continuous DC driving, single-photon emission is signaled by a dip in the coincidence counts at $\tau = 0$, as photons are emitted only one at a time, see \hyperref[fig:Yuan]{Fig.\,\ref*{fig:Yuan}}\,\textcolor{blue}{(c)}. The degree of antibunching is characterized by the value of the second-order autocorrelation function at zero delay $g^{(2)}(0)$, determined by fitting the dip. A value of $g^{(2)}(0) < 0.5$ is the criterion proving that the light originates from a quantum emitter. Under AC excitation, the coincidence histogram consists of a series of peaks separated by the repetition period of the electrical excitation pulses, see \hyperref[fig:Yuan]{Fig.\,\ref*{fig:Yuan}}\,\textcolor{blue}{(d)}. The second-order correlation at zero delay is obtained by comparing the integrated area of the central peak at zero delay ($C_0$) to the mean integrated area of the uncorrelated side peaks ($C$), $g^{(2)}(0) = \frac{C_0}{C}$.
Residual counts in $C_0$ can be due to background luminescence and detector dark counts. Also, the QD emitting a second photon within the same excitation pulse decreases the \emph{purity}, defined as $1-g^{(2)}(0)$, an effect that can be mitigated by shortening the pulse length and increasing the excitation pulse strength (voltage)\,\cite{Kessler2012}. The measured value of $g^{(2)}(0)$ is often mainly limited by the finite timing resolution of the detectors, and it is possible to correct the value of $g^{(2)}(0)$ to estimate the intrinsic purity of the source.
Here, the raw contribution of multi-photon emission was $g^{(2)}(0)=0.34$ %(<\,0.07 taking into account the time resolution of the detectors)
in continuous operation and $g^{(2)}(0) = 0.11$ with 400\,ps length pulses at a repetition rate of 80\,MHz. % demonstrating that the device produced single photons. %with suppressed multi-photon probability.
Multiple emission cycles in a single pulse were avoided by an electrical pulse length shorter than the exciton lifetime ($\approx1$\,ns). 
Ultimately, this proof of principle suggested that standard semiconductor manufacturing technologies could be leveraged to produce efficient electrically driven single-photon sources. Remarkably, this work was reported only two years after the seminal demonstration of an on-demand quantum-dot single-photon source by Michler \emph{et al.}\,\cite{Michler2000}, which was triggered optically (as \hyperref[fig:PNjunctions]{Fig.\,\ref*{fig:PNjunctions}}\,\textcolor{blue}{(a)} illustrates), and their comparable performance metrics highlight how the gap between electrically and optically driven sources has grown since that time.

Whereas studies prior to 2002 were based on resonant carrier injection as shown in \hyperref[fig:Kim1999]{Fig.\,\ref*{fig:Kim1999}}\,\textcolor{blue}{(a)} and \hyperref[fig:PNjunctions]{Fig.\,\ref*{fig:PNjunctions}}\,\textcolor{blue}{(c)}, Yuan\,\emph{et al.} instead employed \emph{above-band}, non-resonant carrier injection. This removed the need for fine voltage tuning and increased the photon flux, in turn allowing for the first correlation measurements. The principle of above-band electrical injection of carriers into a QD embedded in a p-i-n junction is illustrated in \hyperref[fig:PNjunctions]{Fig.\,\ref*{fig:PNjunctions}}\,\textcolor{blue}{(b)}: in its off state, the source does not emit light as electrons and holes are kept in the doped contacts.
%\begin{figure}[t]
%  \centering
%\includegraphics[width=0.9\linewidth]{Figures/AboveBandPrinciple.pdf}
%\vspace{-1cm}
%  \caption{\textbf{Band diagrams showing the principle of electrical injection of carriers in a QD embedded in a p-i-n junction. (a)} Without an applied bias, the carriers stay confined near the electrodes. \textbf{(b)} The bias voltage flattens the bands and the carriers flow in the QD through the wetting layer states. One hole and one electron in the dot form an exciton, which decays while producing a photon.}
%  \label{fig:AboveBand}
%  \vspace{-0.7cm}
%\end{figure}
The source is turned on by applying a sufficient forward bias to flatten the band structure, which results in electrons and holes flowing into the wetting layer and the QD as their energy is greater than the potential defined by the band structure between the contacts and the dot. This scheme is used in the majority of experimental realizations. However, a handful of devices involving resonant injection of charge carriers have been reported, see \hyperref[sect:QD_isolation]{Section \ref*{sect:QD_isolation}}.

%Following the first demonstration of electrically driven single-photon emission, research efforts shifted from proving the concept toward improving performance, which revealed several limitations. Over the past two decades, strategies have been developed to address these challenges. Key experimental techniques established the current state of the art. One of the most urgent limitations of early electrically driven single-photon sources was their low efficiency.

%approaches that have shaped the field and highlight the . We distinguish improvements in efficiency, indistinguishability, and quantum-dot isolation, as well as developments targeting telecommunication-wavelength operation, elevated-temperature performance, and the generation of entangled states.

\FloatBarrier
\label{sect:approaches}
%\FloatBarrier

\section{Efficiency}
\label{sect:efficiency}

Following the first demonstration of electrically driven single-photon emission, research efforts shifted from proving the concept toward improving performance, which revealed several limitations. Over the past two decades, strategies have been developed to address these challenges, and key experimental techniques established the current state-of-the-art. One of the most urgent limitations of early electrically driven single-photon sources was their low efficiency.

\subsection{From electrical pulse to photon detection}
The efficiency of a single-photon source is an important metric for applications such as quantum computing, for which photon loss traditionally imposes an exponential resource overhead as system size increases. However, a specific fault-tolerance threshold requiring the efficiency to be at least $\eta$\,>\,2/3 allows for this error scaling to fall back to a manageable polynomial level\,\cite{Varnava2008}.

\begin{figure}[b]
  \centering
\includegraphics[width=0.9\linewidth]{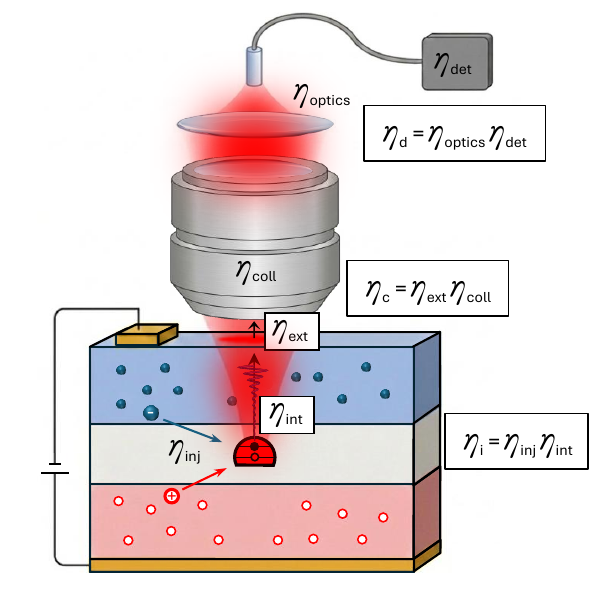}
\vspace{-0.3cm}
  \caption{Sequence of processes following electrical injection in a QD. Injection and radiative decay with efficiency $\eta_{\rm{i}}$, extraction and collection with efficiency $\eta_{\rm{c}}$, followed by transmission and detection with efficiency $\eta_{\rm{d}}$.}
  \label{fig:eff}
  %\vspace{-0.7cm}
\end{figure}

By considering the sequence of events required for the emission of a photon, one can define an efficiency for each step, as depicted in \hyperref[fig:eff]{Fig.\,\ref*{fig:eff}}.
The process begins with the transport of carriers from the electrical contacts to the active region. The \textit{injection efficiency} $(\eta_{\rm{inj}})$ quantifies the probability that a given trigger pulse results in the injection of carriers into the target QD, instead of following other paths. Once carriers are captured by the dot, the \textit{internal quantum efficiency} $(\eta_{\rm{int}})$ defines the probability that an electron-hole pair recombines radiatively to produce a photon, rather than being lost to non-radiative processes. %It is commonly assumed to be near unity for sources based on III–V direct bandgap semiconductor QDs.
The product of these two metrics is also referred to as the \textit{internal efficiency} ($\eta_{\rm{i}} = \eta_{\rm{inj}} \cdot \eta_{\rm{int}}$), representing the probability that an electrical pulse results in a photon emission. % Once a photon is generated, the \textit{outcoupling} or \textit{extraction efficiency} $\eta_{\rm{ext}}$ is the probability that the photon escapes the (typically high-refractive-index semiconductor) material of diode source.%The \textit{external quantum efficiency} $\eta_{\rm{eqe}}$ is the benchmark for the device itself, representing the ratio of photons emitted from the device surface to the number of electrons injected. It can also be written as
%\begin{equation}
%    \eta_{\rm{eqe}} = \eta_{\rm{inj}} \cdot \eta_{\rm{int}} %\cdot \eta_{\rm{ext}}.
%\end{equation}
Once a photon is generated, it must escape the %(high-refractive-index semiconductor) 
diode structure, a process characterized by the \emph{extraction efficiency} ($\eta_{\rm{ext}}$). Then, the photon is collected into the optical system with a probability given by the \emph{collection efficiency} ($\eta_{\rm{coll}}$), e.g.\ via an objective lens. Because these metrics depend on common physical parameters (such as the spatial distribution of light and emission divergence angle) their product is often expressed by the \textit{coupling efficiency} %(also called \textit{collection efficiency} or \textit{extraction efficiency})
($\eta_{\rm{c}}=\eta_{\rm{ext}}\cdot\eta_{\rm{coll}}$). Finally, the remaining transmission and coupling through various optical elements ($\eta_{\rm{optics}}$) and detection of the photon ($\eta_{\rm{det}}$) are successful with probability $\eta_{\rm{d}}=\eta_{\rm{optics}}\cdot\eta_{\rm{det}}$. Thus, the electrical drive is related to the detected photons by
\begin{equation}
    \eta_{\rm{}} = \eta_{\rm{i}} \cdot \eta_{\rm{c}} \cdot \eta_{\rm{d}} = \eta_{\rm{SPS}} \cdot \eta_{\rm{d}}.
    \label{eq:eff}
\end{equation}
%In addition to the various system efficiencies outlined in \hyperref[fig:eff]{Fig.\,\ref*{fig:eff}}, one must also consider coupling between the emitted light from a QD with the optical mode of its surrounding environment. 
For on-demand single-photon sources, a common metric of choice is the \emph{overall efficiency} $\eta_{\rm{SPS}}$ defined in \hyperref[eq:eff]{Eq.\,(\ref*{eq:eff})}.
%\begin{equation}
%\eta_{\rm{SPS}}=\eta_{\rm{i}}\cdot\eta_{\rm{c}}=\eta_{\rm{i}}\cdot\eta_{\rm{ext}}\cdot\eta_{\rm{coll}}
%\label{eq:etaSPS}
%\end{equation}
It is the probability to get one photon collected by the first lens per excitation pulse, measured from the ratio of photon count rate over the excitation rate, factoring out the optical system and detection efficiencies. This metric is also referred to as $g_{\rm{FL}}$ for the coupling efficiency into the first lens\,\cite{Loredo2026}. Note that in the presence of multiphoton emission, the experimental measurement yields an artificially increased value of $\eta_{\rm{SPS}}$, unless corrected.

%Following the establishment of electrically driven QD-based single-photon sources\,\cite{Yuan2002}garuristo, research efforts shifted towards improving device performance and practicality. 
%One of the most pressing challenges for electrical photon sources was low extraction efficiency, mainly due to internal reflection in bulk GaAs.
One way to dramatically enhance the collection efficiency $\eta_{\rm{coll}}$ is to integrate the emitter within a waveguide structure as it directs the light in a well-defined direction, toward the collection lens. If the collectible angle exceeds the emission divergence angle (e.g.\ using a collection objective lens with sufficient numerical aperture), it is common to have $\eta_{\rm{coll}}\approx1$. If the guiding structure also acts as a resonant cavity, which is the case for micropillars\,\cite{Gazzano2013}, the rate of spontaneous emission of the dot into the cavity mode ($\Gamma_{\rm{cav}}$) is increased by the Purcell factor ($F_{\rm P}$), i.\,e.\ $\Gamma_{\rm{cav}}=F_{\rm P}\Gamma_{\rm{0}}$, where $\Gamma_{\rm{0}}$ is the rate of emission by the emitter in a homogeneous medium, without the cavity. We note that the Purcell factor can be expressed as the ratio between the total power radiated by an emitter embedded in an optical cavity and an identical emitter in a homogeneous medium\,\cite{Lewis2026}. Thus, it is common to consider the proportion of exciton recombinations $\beta$ that emit a photon into the intended cavity mode, $\beta = \Gamma_{\rm{cav}}/\Gamma_{\rm{tot}}$, where $\Gamma_{\rm{tot}}=\Gamma_{\rm{cav}} + \Gamma_{\rm{rad}} + \Gamma_{\rm{NR}}$ is the total recombination rate, which includes emission in the target mode, in all other modes ($\Gamma_{\rm{rad}}$) as well as nonradiative recombinations ($\Gamma_{\rm{NR}}$). By substituting $\Gamma_{\rm{cav}}=F_{\rm P}\Gamma_{\rm{0}}$ in the expression of $\beta$, we have $\beta = F_{\rm P} /[F_{\rm P}+ (\Gamma_{\rm{rad}} + \Gamma_{\rm{NR}})/\Gamma_{\rm{0}}]$. In the case where $\Gamma_{\rm{rad}}\approx\Gamma_{\rm{0}}$, i.\,e.\ the rate of emission in background modes stays equal to the natural emission rate in a homogeneous medium, we get $\beta = F_{\rm P} / (F_{\rm P}+1/\eta_{\rm{int}})$ where $\eta_{\rm{int}}=\Gamma_0/(\Gamma_0+\Gamma_{\rm{NR}})$. Considering that every carrier injection results in a radiative emission ($\Gamma_{\rm{NR}}=0$ i.e.\ $\eta_{\rm{int}}=1$), we obtain the commonly used approximation 
\begin{equation}
\beta = \frac{F_{\rm P}}{F_{\rm P}+1}.
\label{eq:betaapproximated}
\end{equation}
Once a photon is inside the cavity mode, the probability it escapes from the intended output, often called the \textit{escape efficiency}, is given by the ratio $\eta_{\rm{esc}}=Q/Q_0$, where $Q_{\rm{}}$ and $Q_0$ are the loaded and intrinsic Q-factors of the cavity, respectively. In the case of a micropillar cavity\,\cite{Moreau2001}, these can be approximated as the measured Q-factor of the cavity itself, and that of the 2D cavity before etching, respectively\,\cite{Barnes2002}. Therefore, the efficiency with which a photon escapes the cavity in the intended spatial mode and direction after an electron injection reads 
\begin{equation}
\eta_{\rm{cav}}=\beta\cdot Q_{\rm{}}/Q_0
\label{eq:etaextcavity}
\end{equation}
and the efficiency chain in the presence of a cavity is
\begin{equation}
    \eta_{\rm{}} = \eta_{\rm{inj}} \cdot \eta_{\rm{cav}} \cdot \eta_{\rm{coll}} \cdot \eta_{\rm{d}} = \eta_{\rm{SPS}} \cdot \eta_{\rm{d}}.
    \label{eq:effcavity}
\end{equation}

\subsection{Experimental realizations of efficient sources}
The coupling efficiency for the first electrically triggered photon source (\hyperref[fig:Yuan]{Fig.\,\ref*{fig:Yuan}}), is estimated to only $\eta_{\rm{c}} \approx 0.5\,\%$, with high internal reflection in bulk GaAs. Here we cover the efforts to enhance $\eta_{\rm{SPS}}$ by improving $\eta_{\rm{i}}$ and $\eta_{\rm{c}}$ via light confinement techniques and advanced injection schemes. To this end, photonic structures traditionally designed to improve the extraction efficiency and enhance the spontaneous emission rate through Purcell effect, e.g.\ micropillar cavities which were rapidly developed for optically driven sources, had to be adapted to electrical injection schemes, alongside the integration with p-i-n junctions and electrical contacts. 
%the Fabrication techniques should be compatible with p-i-n diodes, and keep the QD layer undamaged. e.g. some contact/doping layers require annealing that destroys the dots...

\begin{figure}[b]
  \centering
\includegraphics[width=0.9\linewidth]{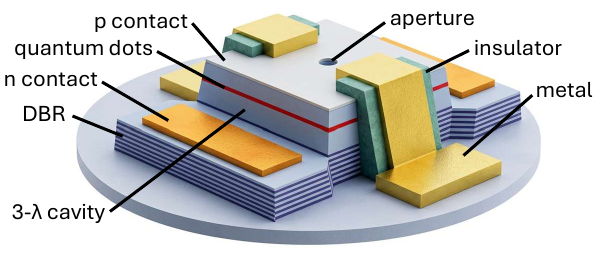}
\vspace{0.2cm}
  \caption{Schematic of the planar cavity photon source designed by Toshiba Research Europe Limited and the Cavendish Laboratory of Cambridge University. This device is used in Bennett\,\emph{et al.}\,\cite{Bennett2005, Bennett2008}, Ward\,\emph{et al.}\,\cite{Ward2007} and Patel\,\emph{et al.}\,\cite{Patel2008}. Reproduced from Ward\,\emph{et al.}, Appl. Phys. Lett. \textbf{90}, 063512 (2007)\,\cite{Ward2007}, with the permission of AIP Publishing.}
  \label{fig:Ward2007Structure}
  %\vspace{-0.7cm}
\end{figure}

In 2005, a collaboration between Toshiba Research Europe and the Cavendish Laboratory in Cambridge proposed the planar cavity shown in \hyperref[fig:Ward2007Structure]{Fig.\,\ref*{fig:Ward2007Structure}} as an alternative to standard micropillar cavities. Bennett\,\emph{et al.}\,\cite{Bennett2005} managed to fabricate the device using standard semiconductor technology compatible with electrical injection requirements.
The structure was made of a %12-period n-doped GaAs/AlGaAs
bottom distributed Bragg reflector (DBR) and a 3-$\lambda$ GaAs cavity, processed using photolithography similar to a conventional light-emitting diode (LED). 
%To avoid structural damage to the dot layer from the annealing required by a p-doped DBR, 
An aluminum layer was deposited on top of the p-doped GaAs, serving simultaneously as a p-contact and as top mirror to increase confinement in the cavity. %and improve the Purcell effect. 
Finally, a 1\,$\upmu$m diameter aperture was etched in the aluminum to allow the extraction of photons and play the role of a filter by isolating the emission of a single QD. Although the authors of Ref.\,\onlinecite{Bennett2005} observed no Purcell effect, the structure enabled a coupling efficiency of $\eta_{\rm{c}} > 2.6\pm0.3\,\%$ (measured with pulsed laser excitation).
\begin{figure}[t]
  \centering
  \includegraphics[width=0.9\linewidth]{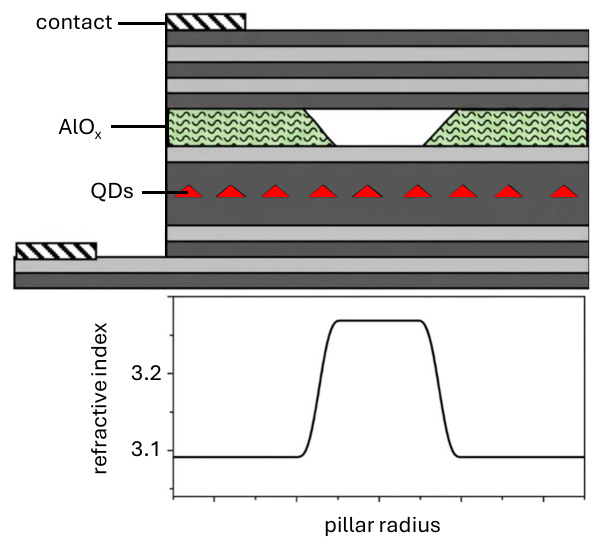}
  \vspace{0.2cm}
  \caption{Schematic of a planar cavity device with 3D light confinement. The light is confined vertically between two DBRs and horizontally by an aluminum oxide layer produced by the wet oxidation of an AlGaAs layer. Reproduced from Ellis\,\emph{et al.}, Appl. Phys. Lett. \textbf{90}, 233514 (2007)\,\cite{Ellis2007}, with the permission of AIP Publishing.}
\label{fig:EllisLightConfin}
%\vspace{-0.7cm}
\end{figure}
\begin{figure*}[t]
\vspace{-0cm}
  \centering
\includegraphics[width=0.9\linewidth]{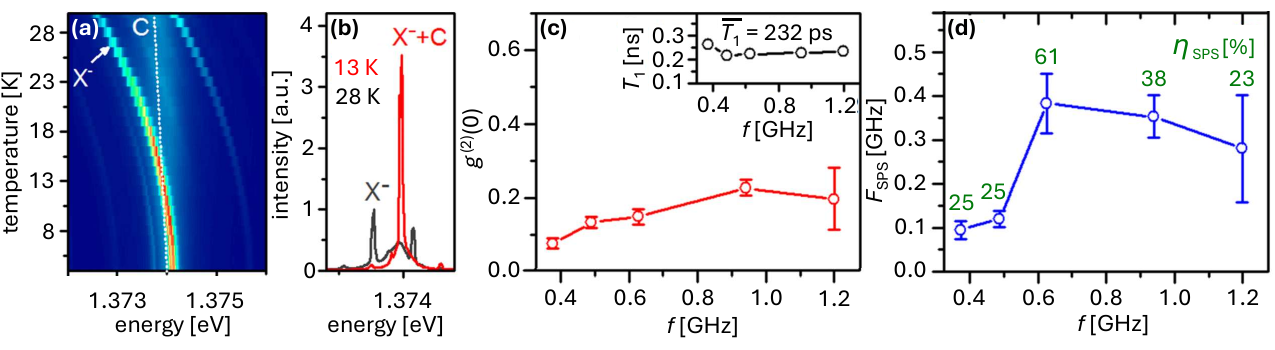}
  \vspace{-0cm}
  \caption{\textbf{Emission from an electrically triggered QD in a micropillar cavity. (a)} Color plot of emission spectra of the QD micropillar versus temperature at 373 MHz. \textbf{(b)} Electroluminescence spectra of the negatively charged exciton X$^{\rm{-}}$ on- and off-resonance with the cavity mode C. \textbf{(c)} Extracted $g^{(2)}(0)$ values as a function of the excitation pulse rate $f$. Inset: decay time $T_1$ of the QD transition, average value $\overline{T_1}=232$\,ps. \textbf{(d)} Single photon emission rate $F_{\rm{SPS}}$ as a function of $f$, and corresponding efficiency $\eta_{\rm{SPS}}$ (green values). Adapted from Schlehahn\,\emph{et al.}, APL Photonics \textbf{1}, 011301 (2016)\,\cite{Schlehahn2016}. Copyright 2016, Authors. Distributed under a \href{https://creativecommons.org/licenses/by/4.0/}{CC BY license}.}
\label{fig:SchlehahnStructure}
  %\vspace{-0.7cm}
\end{figure*}
\begin{figure}[b!]
  \centering
\includegraphics[width=0.9\linewidth]{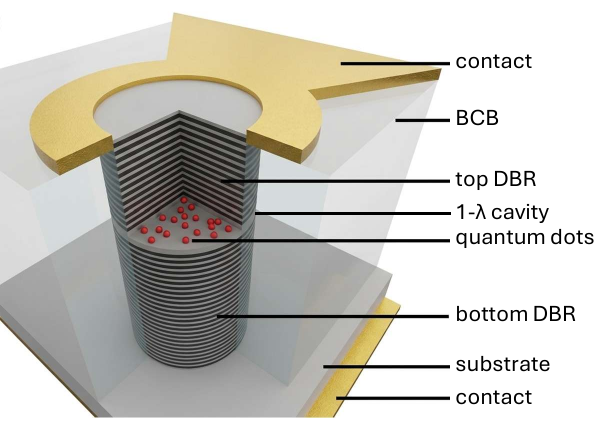}
  \vspace{-0cm}
  \caption{Schematic of a micropillar electrically driven single-photon source. Reproduced from Heindel\,\emph{et al.}, Appl.\ Phys.\ Lett.\ \textbf{96}, 011107 (2010)\,\cite{Heindel2010}, with the permission of AIP Publishing.}
  \label{fig:HeindelStructure}
  %\vspace{-0.7cm}
\end{figure}

The first observation of Purcell enhancement in a single-photon diode was reported by Ellis \emph{et al.}\,\cite{Ellis2007} with a structure that improved lateral light confinement. To achieve this, the cavity was defined by bottom and top DBRs, and the optical mode was confined horizontally thanks to a weak index contrast induced by an oxide aperture of an aluminum-rich AlGaAs layer located near the cavity, highlighted in green on \hyperref[fig:EllisLightConfin]{Fig.\,\ref*{fig:EllisLightConfin}}. This technique yielded a Purcell enhancement of $2.4$, and a follow-up study\,\cite{Ellis2008Apr} demonstrated a record-breaking $\eta_{\rm{SPS}} %=\eta_{\rm{i}}\cdot\eta_{\rm{c}}
=14\pm1\,\%$, with triggered emission at 80\,MHz and $g^{(2)}(0)=0.17$, stable up to 500\,MHz. % For this measurement they assume g2(0)=0 and all photons go in the measured state.the researchers used Lorentzian spectral fitting to analyze the light. They determined that the "entirety of the residual area" in that peak was consistent with background emission from the cavity mode and continuum, rather than multi-photon emission from the QD itself. Therefore, for the purpose of a device efficiency benchmark, they treated the QD as an ideal single-photon emitter.
The research group stressed that this method, in opposition to micropillar cavities, does keep the light far from etched surfaces, the roughness of which induces optical losses. It also has, in addition, a critical implication for single-dot isolation (see \hyperref[sect:QD_isolation]{Section \ref*{sect:QD_isolation}}).

%Depending on the divergence angle of the light emitted from the cavity and numerical aperture of the collection optics, 

%The Purcell factor can be expressed as the ratio between the total power radiated by an emitter embedded in an optical cavity and an identical emitter in a homogeneous medium\,\cite{Lewis2026}. 

%Resonant cavities are engineered to enhance the spontaneous emission rate and the collection efficiency of the light via well-defined spatial emission direction. In such cases, $\eta_{\rm{ext}}$ is usually expressed as a function of the $\beta$-factor measured from $F_{\rm P}$.

%This can be described by the $\beta$-factor $\beta = F_{\rm P}/(F_{\rm P}+1)$ where $F_{\rm P}$ is the Purcell factor. The Purcell factor arises from embedding a QD within an optical cavity such as a micropillar\,\cite{Gazzano2013}, which produces an enhancement in the spontaneous emission rate of the QD. This can be defined as the ratio between the total power radiated by an emitter embedded in an optical cavity and an identical emitter in a homogeneous medium\,\cite{Lewis2026}. %In such a case, the outcoupling efficiency $\eta_{\rm{ext}}$ will be the the ratio of the light escaping from the cavity to the total escaping light, which depends on the device design.

%\addtocounter{figure}{-2}
%\addtocounter{figure}{+1}
Advances in nanofabrication enabled in 2008 the first demonstration of electrically injected QDs embedded in a micropillar cavity\,\cite{Bockler2008}. After etching the pillar, it was buried in a dielectric and planarized to allow the deposition of the top p-contact. Similarly to the previous aluminum-aperture, this contact was shaped as a ring to allow jointly efficient current injection and photon extraction. In 2010, the first micropillar single-photon source was reported by Heindel\,\emph{et al.}\,\cite{Heindel2010} (\hyperref[fig:HeindelStructure]{Fig.\,\ref*{fig:HeindelStructure}}). %who used a lower density InAs QD layer.
%The first demonstration of a single-photon source integrated with an electrically-injected micropillar cavity\,\cite{Bockler2008} was reported by Heindel\,\emph{et al.}\,\cite{Heindel2010}, see \hyperref[fig:HeindelStructure]{Fig.\,\ref*{fig:HeindelStructure}}: 
%In 2010 and for the first time, researchers tackled the challenge of applying electrical contacts to high Q-factor, low mode volume microcavities. % todo should we explain what it is?........ 
%Heindel\,\emph{et al.}\,\cite{Heindel2010} used molecular beam epitaxy (MBE) and advanced lithography to create micropillars with lateral current injection schemes: \hyperref[fig:HeindelStructure]{Fig.\,\ref*{fig:HeindelStructure}}.
%molecular beam epitaxy (MBE) was used to fabricate an undoped, 1-$\lambda$ GaAs cavity with a low-density layer of self-assembled InAs QDs sandwiched between %an upper p-doped %13-pair 
%DBR and a lower n-doped %26-pair 
%DBR %made of AlAs/GaAs mirror pairs, 
%doped DBRs, grown on top of an n-doped GaAs substrate. 
%The devices were driven by an electrical pulse generator providing pulses down to 200\,ps at repetition rates up to 250\,MHz.
%After etching the pillars, the sample was planarized, 
%using benzocyclobutene (BCB),
%allowing for the subsequent deposition of a ring-shaped electrical contact on top of the structure.
%Under 220\,MHz pulsed excitation, the experiment focused on emission from charged excitons to demonstrate a record-breaking efficiency harnessing the micropillar structure resonant with the emission at approximately 31.5\,K. 
Importantly, the authors introduced a so-called $\delta$-doped layer near the dots, which is a thin and highly n-doped sheet providing electrons, that allowed to specifically target negatively charged exciton states, thus providing a high internal quantum efficiency $\eta_{\rm{int}}$ by reducing the population of dark states.
For a micropillar of $3\,\upmu$m diameter, measurements of count rates yielded $\eta_{\rm{SPS}}=34 \pm 7\,\%$.
\hyperref[eq:betaapproximated]{Eqs.\,(\ref*{eq:betaapproximated})} and \hyperref[eq:etaextcavity]{(\ref*{eq:etaextcavity})} yielded $\eta_{\rm{cav}}=47\%$. In the case of a $2\,\upmu$m-diameter pillar, the overall efficiency dropped to $\eta_{\rm{SPS}}=12.5 \pm 2.0\,\%$, whereas the cavity extraction efficiency increased to $\eta_{\rm{cav}}=61\%$. Using $\eta_{\rm{coll}}\approx1$ in \hyperref[eq:effcavity]{Eq.\,(\ref*{eq:effcavity})}, the authors concluded that pillars with a smaller diameter limit the efficiency due to non-radiative recombination occurring at the micropillar sidewalls and the resulting carrier losses, lowering the injection efficiency $\eta_{\rm{inj}}$.
%All of these improvements combined allowed the authors to measure an overall efficiency $\eta_{\rm{SPS}}=\eta_{\rm{inj}}\eta_{\rm{int}}\eta_{\rm{ext}}\eta_{\rm{coll}}$ of $34 \pm 7\,\%$, and an extraction efficiency of $\eta_{\rm{ext}}=61\%$. However, these two highest efficiencies were obtained from different devices with different diameters. Indeed, this study revealed an interesting tradeoff with micropillar cavities and electrical injection: although a smaller diameter typically improves lateral confinement, mode volume, and enhances extraction efficiency, proximity with the sidewalls leads to nonradiative recombination or current leakage. Thus, the extraction improvement is compensated for by a decrease in the internal $\eta_{\rm{int}}$ and injection $\eta_{\rm{inj}}$ efficiencies which altogether reduce the overall efficiency $\eta_{\rm{SPS}}$. (\hyperref[fig:Yuan]{Figs.\,\ref*{fig:Yuan}},\,\hyperref[fig:Ward2007Structure]{\ref*{fig:Ward2007Structure}})
The authors could demonstrate a single-photon emission rate of $35 \pm 7$\,MHz, a Purcell factor of 4 reducing the radiative lifetime to 296\,ps, with a purity as low as $g^{(2)}(0)=0.13 \pm 0.05$, for a pillar diameter of $3\,\upmu$m. %NOTE THAT ETA_CAV IS NOTED ETA EXT IN HEINDEL2010 AND SCHLEHAHN2016

%\begin{figure*}[!t]
%  \centering
%  \includegraphics[width=1\linewidth]{Figures/schstr.png}
%  \caption{Electrically driven QD-based single photon source with micropillar. (a) Scanning electron microscopy image (left) and schematic (right). (b) Color plot of emission spectra of a QD micropillar vs. temperature at 373 MHz. (c) EL spectra of the X- emission on and off-resonance with the cavity mode C. (d) Coincidence histograms and fits for increasing excitation repetition rate $f$. Extracted $g^{(2)}(0)$ values (red) are depicted in (e) as a function of $f$. Inset: extracted decay time of the QD transition. (f) Single photon emission rate $F_{\rm{SPS}}$ as a function of $f$, and corresponding efficiency $\eta_{\rm{SPS}}$. Figure adapted from Schlehahn\,\emph{et al.}\,\cite{Schlehahn2016}.}
%  \label{fig:SchlehahnStructure}
  %\vspace{-0.7cm}
%\end{figure*}

Six years later, the same research group pushed the overall efficiency to $\eta_{\rm{SPS}}=61 \pm 11\,\%$\,\cite{Schlehahn2016}. For this, a similar micropillar cavity electrical source (\hyperref[fig:HeindelStructure]{Fig.\,\ref*{fig:HeindelStructure}}) was fabricated with a pillar diameter of $2\,\upmu$m, although it was operated at high modulation frequencies, up to $1.2$\,GHz. This proved to be effective to reduce the impact of nonradiative recombination at the etched sidewalls of the pillar to increase $\eta_{\rm{inj}}$. Indeed, the researchers discovered that the spatial current density distribution within the dot layer is frequency-dependent, and by operating at an optimal repetition frequency $f=625$\,MHz, as shown in \hyperref[fig:SchlehahnStructure]{Fig.\,\ref*{fig:SchlehahnStructure}}\textcolor{blue}{(d)}, they achieved a maximized electrical injection efficiency that approached the theoretical outcoupling limit (the rate of photons was $F_{\rm{SPS}}=383 \pm 68$\,MHz, yielding the record overall efficiency $\eta_{\rm{SPS}}=F_{\rm{SPS}}/f$ comparable to the estimated $\eta_{\rm{cav}}\approx53\,\%$), concluding with \hyperref[eq:effcavity]{Eq.\,(\ref*{eq:effcavity})} that nearly every electrical trigger pulse resulted in the successful injection of a carrier into the QD, i.e.\ $\eta_{\rm{inj}}$ approached 100\,\%. 
%The limiting factor was identified as the frequency-dependent spatial current density distribution, \hyperref[fig:SchlehahnStructure]{Fig.\,\ref*{fig:SchlehahnStructure}}\textcolor{blue}{(d)}. 
A minimum two-photon emission probability of $g^{(2)}(0)=0.076 \pm 0.014$ was measured, with an average radiative lifetime $\overline{T_1}=232\,$ps, see \hyperref[fig:SchlehahnStructure]{Fig.\,\ref*{fig:SchlehahnStructure}}\textcolor{blue}{(c)}. This time, the single dot emission was in resonance with the cavity at a temperature of 13\,K as shown in \hyperref[fig:SchlehahnStructure]{Fig.\,\ref*{fig:SchlehahnStructure}}\textcolor{blue}{(a,b)}, sufficiently low to reduce phonon-induced pure dephasing (see \hyperref[sect:indistinguishability]{section \ref*{sect:indistinguishability}}) and enable the measurement of the indistinguishability of the photons, reaching $41.1 \pm 9.5\,\%$. %These results are reported on Fig.\,\ref{fig:SchlehahnStructure}. %This is the first actual demonstration of indistinguishable photons from a diode relying only on natural Purcell enhancement.

%These experiments converge in identifying the factors limiting indistinguishability: the electric field noise generated by fluctuating charge in traps, and the time jitter inherent to electrical injection. We note that advanced methods able to lower the injection timing jitter below 50\,ps were explored a few years earlier. For instance, filtering the emissions spectrally with a time-varying Stark shift pushes the HOM visibility to 64\% while sacrificing the brightness\,\cite{Bennett2008,Patel2010}.

Aside from the common micropillar architecture, different platforms such as photonic crystal cavities can be leveraged to obtain Purcell enhanced emission rates in QD-based diodes\,\cite{Francardi2008}. These are specially efficient for coupling the light into in-plane on-chip integrated photonic circuits.
A comparison of the studies aiming to enhance the efficiency of electrical sources is given in \hyperref[tab:efficiency_summary]{Table\,\ref*{tab:efficiency_summary}}. The last row shows a state-of-the-art achievement of an optically driven source with similar structure. We note that using open microcavities in a plano-concave Fabry-Pérot configuration (tunable spatially and spectrally), $\eta_{\rm{i}}\eta_{\rm{c}}\eta_{\rm{optics}}=71.2\,\%$ has been reported\,\cite{Ding2025}. Recently, advanced solutions to improve the collection efficiency of low-footprint QD-based sources have been reported, e.g.\ using fiber pigtailing\,\cite{Margaria2025} or light collimation via monolithically integrated metasurfaces that also serve to engineer light properties such as polarization or orbital angular momentum\,\cite{Ma2026b}. These advances are expected to enhance the performance of electrically driven photon sources as well.
\begin{table}[h]
    \centering
    %\vspace{0.3cm}
\caption{Approaches to enhance the efficiency of electrical single-photon sources. %$\eta_{\rm{SPS}}$ is the probability of getting a single photon out of the device per electrical excitation pulse.
The bottom row is representative of the efficiency reached by state-of-the-art optically triggered micropillar sources.}
    \begin{tabular}{@{}lccc@{}}
        %\toprule
Study (year) & Solution & Efficiency [\%]\\ \midrule
Bennett (2005)\,\cite{Bennett2005} & Microcavity & $\eta_{\rm{c}} > 2.6 \pm$ 0.3 \\ 
%Ellis 2007 & Oxide-apertured 2D cavity & $\beta \approx$ 60\% \\ \hline
Ellis (2008)\,\cite{Ellis2008Apr} & Apertured 2D cavity & $\eta_{\rm{SPS}}=14 \pm 1$  \\ 
Heindel (2010)\,\cite{Heindel2010} & Micropillar & $\eta_{\rm{SPS}}=34 \pm 7$   \\ 
Schlehahn (2016)\,\cite{Schlehahn2016} & Micropillar  & $\eta_{\rm{SPS}}=61 \pm 11$  \\ \midrule
Somaschi (2016)\,\cite{Somaschi2016} & Micropillar  & $\eta_{\rm{SPS}}=65 \pm 7$  \\
\bottomrule
\end{tabular}
\label{tab:efficiency_summary}
\end{table}

%\FloatBarrier
\section{Indistinguishability}
\label{sect:indistinguishability}

\subsection{Measurement of interference visibility}
% INTRO & DEFINITION
If some quantum photonic applications such as random number generation or specific communication protocols are realizable with efficient high-purity photon sources, other implementations including linear optical quantum computing demand in addition that the photons are \emph{indistinguishable} in order to leverage two-photon interference. The usual way to measure the indistinguishability of two photons is through the \emph{visibility} ($V$) obtained via the Hong-Ou-Mandel (HOM) interference effect\,\cite{Hong1987}: when two photons are incident on respective inputs of a 50:50 beam splitter (BS), they always exit together through the same output port if they are indistinguishable. In practice, an unbalanced Mach-Zehnder interferometer is used, in which the optical path splits at a first beam splitter, and merges again at a second beam splitter. In between, a time delay $\Delta \tau$ and half-wave plates enable to tune the relative temporal overlap and polarization of the photons.

In DC excitation regime, the photons enter the interferometer at random times. Coincidence count rates $g^{(2)}_\parallel(t)$, $g^{(2)}_\perp(t)$ are measured after the interferometer for parallel and orthogonal relative polarization, respectively.
The visibility is defined as the normalized difference between these two correlations at zero delay,
\begin{equation}
    V = \frac{g^{(2)}_\perp(0) - g^{(2)}_\parallel(0)}{g^{(2)}_\perp(0)}
\end{equation}

Under AC excitation at a repetition period $T_{\rm{rep}}$, the interferometer delay is set to match the excitation period ($\Delta \tau = T_{\rm{rep}}$), ensuring the measurement of interference between photons of subsequent pulses. The visibility is extracted by comparing the integrated area of the central coincidence peak at zero delay ($C_0$) to the mean area of the uncorrelated side peaks ($C$),
\begin{equation}
    V = 1 - 2 \frac{C_0}{C}.
\end{equation}

\subsection{Mechanisms of quantum decoherence}

To achieve maximum Hong-Ou-Mandel interference visibility, the two photons must be strictly indistinguishable across all degrees of freedom, sharing identical polarization, transverse spatial modes, spectral distributions, temporal wavepacket envelopes, and arrival times at the beam splitter. When a semiconductor QD is charged with an exciton, the electron-hole pair recombines to emit a photon in a characteristic time $T_1$, called the \emph{radiative time} or \emph{lifetime} (and associated to it the radiative recombination rate $\Gamma_0=1/T_1$). In practice, before recombination, the exciton interacts with phonons and surrounding charges. These thermal and electrostatic fluctuations randomly disturb the state of the QD (broadening of the emission spectrum) at a characteristic dephasing rate $\gamma_\varphi$ or equivalently the pure dephasing time $T_\varphi=1/\gamma_\varphi$.
%\begin{equation}
%    \frac{1}{T_2} 
%    =
%    \frac{1}{2T_1}
%    +
%    \gamma_{\rm{ph}}.
%    \label{eq:T2equation}
%\end{equation}
Pure dephasing deteriorates the coherence of the emitted photons at a specific rate
\begin{equation}
    \gamma=\frac{\Gamma_0}{2} +\gamma_\varphi.
    \label{eq:pure_deph}
\end{equation}
Equivalently in the time domain, it shortens the time window during which photons can interfere as they keep a well defined phase, known as the \emph{coherence time} defined by %These characteristic times are related by
\begin{equation}
T_2 = \frac{1}{\gamma}.
\label{eq:T2equation}
\end{equation}

\begin{figure}[b]
    \centering
\includegraphics[width=0.9\linewidth]{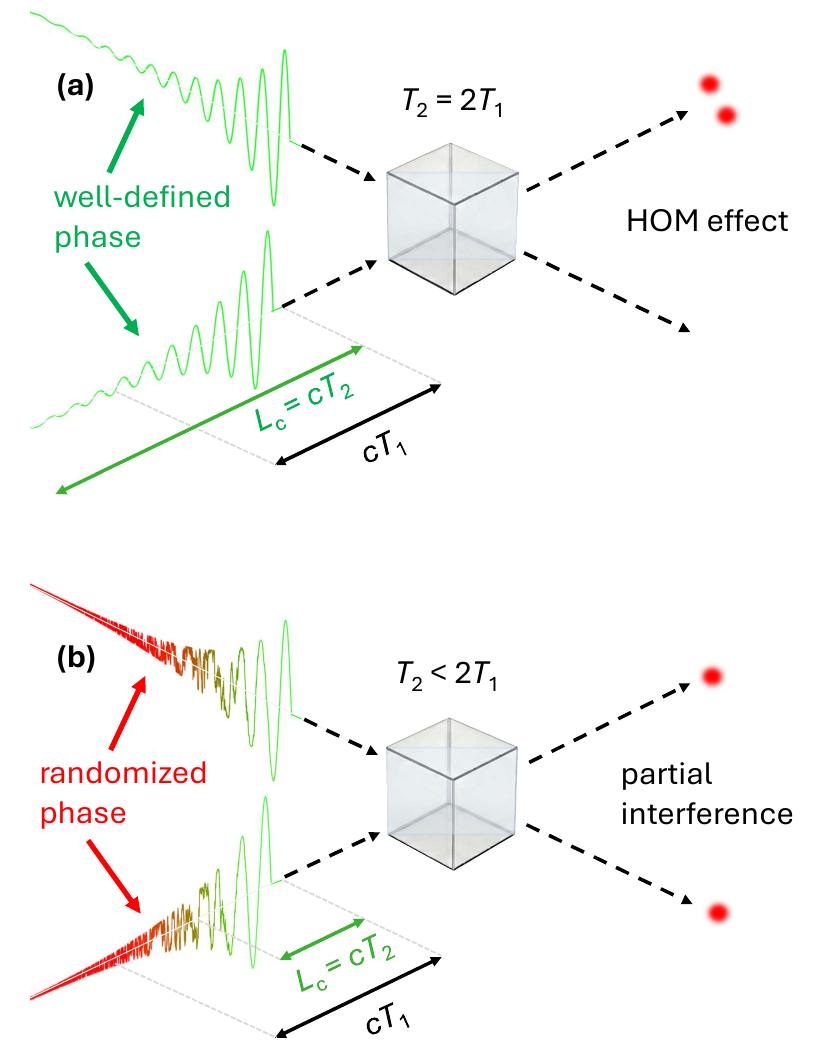}
        \vspace{0cm}
    \caption{\textbf{Hong-Ou-Mandel interference; two photons are simultaneously incident on a beam splitter. (a)} The photons are indistinguishable because their phase remain correlated as the coherence time $T_2$ exceeds the lifetime $T_1$. Consequently, the HOM effect causes both photons to exit through the same output port. \textbf{(b)} The dephasing rate $\gamma_\varphi$ is fast enough to randomize the phase relation (highlighted in red) within the radiative lifetime, $T_2<2T_1$, so the indistinguishability drops and the likelihood of photons leaving in different paths increases, destroying the interference visibility.}
    \label{fig:HOM_scheme}
\end{figure}

Pure dephasing implies a limit\,\cite{Santori2002,Bylander2003} on HOM visibility
\begin{equation}
    V_{\rm{\max}} = \frac{T_2}{2T_1} %= \frac{1}{1 + \frac{2T_1}{T_{\rm{ph}}}} 
    = \frac{1}{1 + 2T_1\gamma_\varphi}.
    \label{eq:coherence}
\end{equation}
If the coherence time $T_2$ equals twice the lifetime $T_1$, there is no pure dephasing, and $V_{\rm{\max}}=1$. In that case, the indistinguishability of the photons is not limited by pure dephasing. However, if the pure dephasing rate $\gamma_\varphi$ is fast enough to affect the dot at the time scale of the photon emission ($T_1$), the phase of the photon will be randomized, and it loses its ability to interfere with another photon. \hyperref[fig:HOM_scheme]{Fig.\,\ref*{fig:HOM_scheme}} represents the Hong-Ou-Mandel interference in two situations; two photons with a constant phase relation, \hyperref[fig:HOM_scheme]{Fig.\,\ref*{fig:HOM_scheme}}\textcolor{blue}{(a)}, and in opposition, two photons emitted from a QD suffering from pure dephasing, which reduces the coherence time $T_2$ and coherence length $L_{\rm{c}} = cT_2$ of the photons, partially destroying their indistinguishability, \hyperref[fig:HOM_scheme]{Fig.\,\ref*{fig:HOM_scheme}}\textcolor{blue}{(b)}. Naturally, when operating an electrically driven photon source, the motion of electric charges due to the current passing through the diode is a principal cause of decoherence. When these charge fluctuations are fast compared to the radiative lifetime, they produce pure dephasing as shown in \hyperref[eq:effcavity]{Eq.\,(\ref*{eq:pure_deph})}, that directly limits the visibility by scrambling the phase of the photon as it is emitted. Slower, quasi-static charge fluctuations instead produce inhomogeneous spectral broadening (e.g.\ Gaussian rather than Lorentzian lineshapes) that also hinders interference between photons separated by longer delays. Reducing charge-noise-induced decoherence in order to improve two-photon interference visibility constitutes one of the central challenges of electrically driven sources, and remains their main limitation. In contrast, resonant optical excitation inherently minimizes the dephasing related to charge noise, as a resonant $\pi$-pulse drives the excitation directly into the QD transition.

\subsection{Routes toward high indistinguishability}
% PATEL 2008

The first experimental study of photon indistinguishability in electrically driven photon sources was reported by Patel\,\emph{et al.}\,\cite{Patel2008} who used the planar microcavity LED design shown in \hyperref[fig:Ward2007Structure]{Fig.\,\ref*{fig:Ward2007Structure}} (with 1-$\lambda$ cavity and additional top DBR) to demonstrate HOM two-photon interference and investigate the coherence time using a continuous stream of photons.
%was used in a novel experiment. %This time, the emitters were switched to InGaAs/GaAs QDs, the cavity was shortened to 1-$\lambda$, and a two-period GaAs/AlGaAs DBR was added above the cavity, creating a more strongly confining microcavity structure before the aluminum mask was applied. Also, the apertures were enlarged from 1 to 2\,$\upmu$m diameter.
%The coherence time of the emitting state was measured by Fourier transform spectroscopy. The interference measurements were performed with a fiber-coupled Mach-Zehnder interferometer using post selection, after filtering the emission with a monochromator. Unlike previous studies relying on pulsed excitation, this approach utilized a DC injection scheme to achieve higher count rates and simplify the experimental setup by eliminating the need to match temporal delays in the interferometer. 
The authors demonstrated a coherence time of up to $T_2=400$\,ps, identified as the largest reported value for an \mbox{InGaAs/GaAs} QD in a microcavity at the time, whereas more recently $T_2>1$\,ns have been reported\,\cite{Anderson2020}. In comparison, the radiative lifetime was measured to be $T_1=800$\,ps, not affected by any measurable Purcell effect (the cavity here only serves to enhance the collection of photons). Following \hyperref[eq:T2equation]{Eq.\,(\ref*{eq:T2equation})}, this yields a pure dephasing time $T_{\varphi}=533$\,ps, slightly shorter than $T_1$. 
The longest coherence time was obtained at low injection current (30\,$\upmu$A), and the authors demonstrated that increasing the current would induce charge fluctuations in the vicinity of the QDs, in turn decreasing the coherence. This paper revealed the tradeoff between coherence time obtained at low injection current, and high brightness achievable with higher current. The visibility was $33 \pm 6\,\%$, limited by the temporal resolution of the detection (428\,ps), rather than a lack of wave function overlap. Note that the maximal visibility given by \hyperref[eq:coherence]{Eq.\,(\ref*{eq:coherence})} does not hold here, in the presence of a continuous excitation scheme and postselective interference.
\begin{figure}[t]
  \centering
  \includegraphics[width=0.9\linewidth]{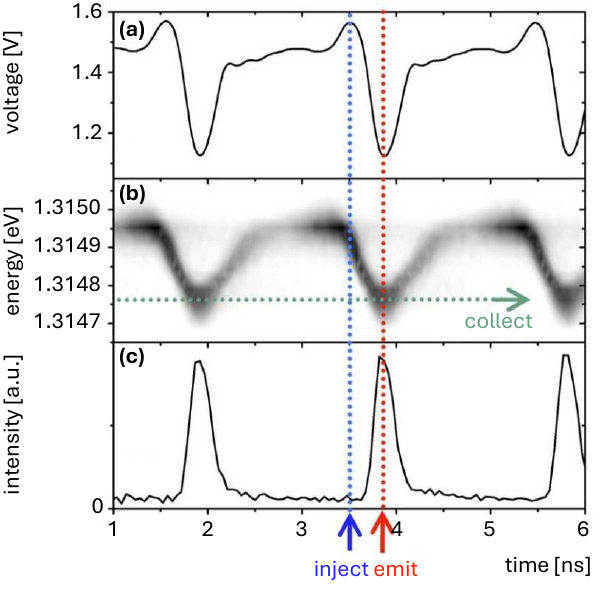}
  \caption{\textbf{Electrical excitation pulse-shaping for reduced emission time window. (a)} A positive pulse injects carriers into the QD, and the voltage is immediately reduced to emit a photon at the collection energy. \textbf{(b)} Time-varying Stark shift due to the applied voltage pulse. \textbf{(c)} Photons are collected only when the voltage is minimal, at well-known times. Reproduced from Bennett\,\emph{et al.}, Appl. Phys. Lett. \textbf{92}, 193503 (2008)\,\cite{Bennett2008}, with the permission of AIP Publishing.}
  \label{fig:Bennett2008}
  %\vspace{-0.7cm}
\end{figure}

In parallel to this study, the same device was characterized under pulsed excitation to maximize visibility/indistinguishability (Bennett \emph{et al.}, Ref.\,\onlinecite{Bennett2008}). Indeed, owing to a pulse engineering technique, the authors were able to filter out the single photons which are emitted slowly, to exclusively measure photons emitted fast in comparison to the decoherence time. This was achieved by applying a negative voltage bias shortly after the positive injection voltage pulse, in order to Stark-shift the emission wavelength into a narrow spectral window, shown by the green arrow in \hyperref[fig:Bennett2008]{Fig.\,\ref*{fig:Bennett2008}}\textcolor{blue}{(b)}. A narrow-linewidth monochromator combined with the adequate duration and amplitude of the tuning pulse allowed to control the time interval during which the measurement was performed. This technique yielded two-photon interference with a visibility of $60 \pm 4\,\%$ ($64 \pm 4\,\%$ after correcting for dark counts), and $g^{(2)}(0) = 0.03 \pm 0.01$. Using \hyperref[eq:coherence]{Eq.\,(\ref*{eq:coherence})}, along with the lifetime $T_1=800$\,ps and coherence time $T_2=60$\,ps of the source, the authors calculated a pure dephasing time $T_{\varphi}=62$\,ps, which altogether should have led to a visibility below $V_{\rm{max}} = T_2/2T_1\approx 3.75\,\%$ under fixed bias or optical excitation. Note that the employed filtering technique inherently discards a large portion of the emitted photons that fall outside the selected window, reducing the overall count rate.

These first experimental results were soon corroborated by a follow-up study by Patel\,\emph{et al.}\,\cite{Patel2010},
%provided a comprehensive investigation into this first electrically driven on-demand single-photon source capable of emitting indistinguishable photons. 
which introduced a unified model for the interference of photons with a Lorentzian spectrum, providing a framework to describe two-photon interference for both DC and AC electrical drives.
In the DC regime, the researchers proved that the single-photon coherence time is strongly dependent on the injection current; $T_2$ drops as the current increases due to dephasing caused by the fluctuating charge environment near the QD, as inferred in Ref.\,\onlinecite{Patel2008}. It was formally shown that the 33\% visibility of the DC experiment was entirely limited by the detection resolution. The model predicted it would rise significantly (to over 70\,\%) if faster detectors (100\,ps resolution) were used. The authors highlighted the benefit of the two-pulse technique ($g^{(2)}(0) = 0.03$) with experimental evidence that the purity is limited to $g^{(2)}(0) = 0.25 \pm 0.03$ with a single injection pulse (i.e. carrier injection and photon collection occur at the same time), delivering an additional demonstration of the two-pulse injection technique advantage.
%A challenge unique to electrical excitation is the synchronization difficulty arising from the stochastic nature of carrier injection and capture. Unlike optical pulses, which can precisely and nearly instantaneously excite a state, electrical excitation involves randomly-timed steps, namely the transport of carriers through the doped and intrinsic regions of the diode, the finite and random capture time required for these carriers to be trapped by the potential of the QD to form an exciton [REF], and the exciton decay time, i.e. how long the exciton stays in the dot before decaying ($T_1$). These stochastic processes cause an emission time jitter, defined as the temporal uncertainty between the application of the electrical trigger pulse and the actual moment a photon is emitted. In the case this jitter is long compared to the temporal length of the photon ($T_1$), the wavefunctions cannot be deterministically overlapped with each other.

\begin{figure}[b]
  \centering
  \vspace{-0cm}
\includegraphics[width=0.9\linewidth]{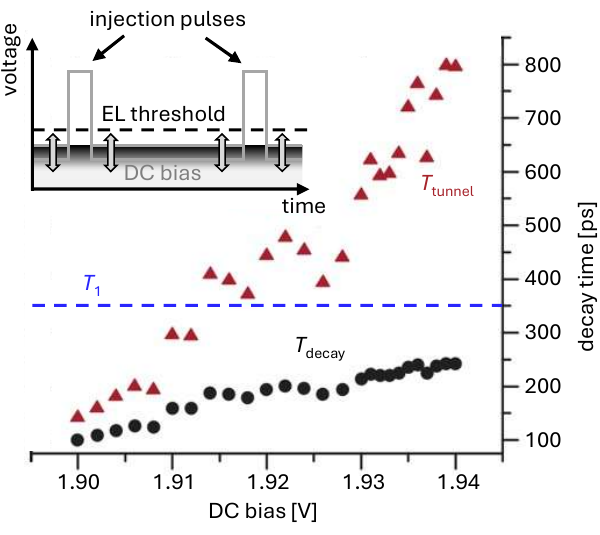}
  \vspace{-0cm}
  \caption{Measured decay time and calculated (out)tunneling time as a function of the DC bias superposed to 200\,MHz excitation voltage pulses (inset). Low DC bias increases the band bending which enhances tunneling out of the dot. Reproduced from Hargart\,\emph{et al.}, Appl. Phys. Lett. \textbf{102}, 011126 (2013)\,\cite{Hargart2013}, with the permission of AIP Publishing.}
  \label{fig:Hargart2013}
  %\vspace{-0.7cm}
\end{figure}
%TODO 25.05.2026
Another temporal filtering technique aiming at high indistinguishability was proposed by Hargart\,\emph{et al.}\,\cite{Hargart2013}, who showed in 2013 that the exciton decay time can be artificially reduced by creating a fast non-radiative channel. 
This was achieved by engineering an increased escape rate of carriers out of the dot through tunneling, eventually overcoming the radiative decay rate and most importantly the dephasing rate. On top of effectively quenching photons which are emitted slowly (and thus more sensitive to dephasing), this technique would reduce the emission timing jitter.
In practice, tunneling of carriers out of the dot was enhanced by reducing the constant DC bias applied between electrical injection pulses. Previous pulsed electrical injection schemes had maintained a constant bias just below the electroluminescence threshold between successive small-amplitude pulses. Lowering this bias (see inset of \hyperref[fig:Hargart2013]{Fig.\,\ref*{fig:Hargart2013}}) increases the band bending and, consequently, the electric field across the dot, thereby accelerating the carrier extraction through tunneling\,\cite{Bennett2005E}. As shown in \hyperref[fig:Hargart2013]{Fig.\,\ref*{fig:Hargart2013}}, the authors could measure the total decay time as a function of this constant bias, and assuming a constant known radiative lifetime ($T_1\approx 350$\,ps), deduce the tunneling time $T_{\rm{tunnel}}$ through the relation 
%Following a 2005 study by Bennett\,\emph{et al.}\,\cite{Bennett2005E} who evidenced the decay time reduction associated with this effect, the authors experimentally reduced the background voltage, and measured the total decay rate $T_{\rm{decay}}^{-1}$ with time-correlated single-photon counting. As the decay rate is equal to the sum of the radiative decay rate and the direct tunneling rate out of the dot,
\begin{equation}
    \frac{1}{T_{\rm{decay}}}=\frac{1}{T_{1}}+\frac{1}{T_{\rm{tunnel}}}.
\end{equation}
By optimizing the tunneling channel, the group achieved an exciton decay time as low as $T_{\rm{decay}}=40$\,ps (detection-limited)
at 2\,GHz repetition rate, with $g^{(2)}(0)=0.27$. The best measured purity was observed at 200\,MHz, with $g^{(2)}(0)=0.088$, when the separation between pulses is much larger than the exciton lifetime, ensuring that the excitonic emission from one pulse has completely decayed before the next pulse arrives. % if T1 is long, the click can happen at different times.
%First, ensuring that the photon is emitted within a much tighter window allows to enhance wavefunction overlap at a beam splitter.
In addition to enabling high repetition rate, forcing the emission to happen in a window roughly 10 times shorter than the natural lifetime $T_1$, the researchers improved the coherence of the wavepacket by reducing the emission time jitter, which is expected to considerably improve the indistinguishability. The authors note, however, that the short decay time reached in that way fundamentally reduces the achievable brightness, similarly to the two-pulse technique developed in Ref.\,\onlinecite{Bennett2008}.
%the short decay time is synonym of a reduction of the emission time jitter by roughly one order of magnitude, when compared to the natural radiative lifetime $T_1$ of the QDs. By

\hyperref[tab:indistinguishability_summary]{Table\,\ref*{tab:indistinguishability_summary}} summarizes the visibility $V$ reached by electrically triggered photon sources based on QDs harnessing different techniques. In comparison, sources based on optical drive demonstrate substantially higher indistinguishability, enabling measurements with photons emitted by independent sources\,\cite{Pollet2026}. %, and it should be noted that temporal filtering and lifetime reduction are inherently detrimental to the repetition rate.

\begin{table}[h]
    \centering
    %\vspace{0.3cm}
\caption{Approaches to enhance the indistinguishability of electrically driven single photon sources. The bottom row is for comparison against state-of-the-art optically triggered QD micropillar sources (corrected data).}
    \begin{tabular}{@{}lccc@{}}
        %\toprule
Study (year) & Solution & $V$ [\%]\\ \midrule
Patel (2008)\,\cite{Patel2008} & Low current & $33 \pm 6$ \\ 
Bennett (2008)\,\cite{Bennett2008} & Temporal filter &  $64 \pm 4$\\ 
 Hargart (2013)\,\cite{Hargart2013} & Enhanced decay rate & -- \\ 
Schlehahn (2016)\,\cite{Schlehahn2016} & Low $T_1$ (Purcell)  & $41.1 \pm 9.5$ \\ \midrule
Somaschi (2016)\,\cite{Somaschi2016} & Resonant $\pi$-pulse  & $99.56\pm0.45$ \\
\bottomrule
\end{tabular}
\label{tab:indistinguishability_summary}
\end{table}

\FloatBarrier
\section{Quantum Dot Isolation}
\label{sect:QD_isolation}

To utilize a QD as a source of photons, it is essential to isolate the emission of a single dot from the surrounding emissions of its neighbors and the bulk semiconductor environment. As seen in the previous sections, isolation (collecting light from a single dot) is essential to probe fundamental physics and achieve high photon purity. %, enhance performance by integrating a QD in a microcavity in turn increasing repetition rate, collection efficiency and indistinguishability. 
In epitaxial processes like the Stranski-Krastanov growth\,\cite{Stranski1937,Markov1983}, these dots form at random positions in large ensembles containing millions of individual emitters. In order to isolate a single dot, various methods have been used. For instance, micron-sized apertures can ensure light is only collected from the tiny region under the hole, which ideally contains only one dot (\hyperref[fig:Yuan]{Figs.\,\ref*{fig:Yuan}},\,\hyperref[fig:Ward2007Structure]{\ref*{fig:Ward2007Structure}}). Also, etching of the semiconductor material into small micropillars, microdisks, or nanowires can be used to isolate a small number of dots (\hyperref[fig:HeindelStructure]{Fig.\,\ref*{fig:HeindelStructure}}). Naturally, the growth of QDs with low surface density is a complementary requirement\,\cite{Shang2024} also allowing to pattern structures aligned to a given dot location\,\cite{Barua2026}. Also, buried stressors that enhance the growth of dots at defined positions allow single-dot operation\,\cite{Gaur2026}. This section focuses on efforts and techniques that have been reported to isolate QDs in electrically driven sources. %TODO could that paragraph terminate in a more accurate way?

\subsection{Current-confining apertures}

While proposing their device featuring the horizontal confinement of light via an oxide aperture mentioned in \hyperref[sect:efficiency]{section \ref*{sect:efficiency}} (see \hyperref[fig:EllisLightConfin]{Fig.\,\ref*{fig:EllisLightConfin}}), the researchers at Toshiba Research Europe and Cavendish Laboratory highlighted in a paper by Ellis\,\emph{et al.}\,\cite{Ellis2006} that in addition to light confinement, the aluminum oxide aperture proves useful to electrically isolate a single QD from a larger ensemble. By using the wet oxidation to form an insulating ring\,\cite{Zinoni2004}, the researchers successfully restricted current injection so that only one specific dot responded to the applied voltage, see Ref.\,\onlinecite{Ellis2008Nov}. Therefore, this research opened a path to reduce the active area of the device by confining the electrical current in a point on the QD layer, dramatically reducing the number of excited QDs. It provides lateral confinement for both the electrical current and the optical mode, with the integration of a planar microcavity.

\begin{figure}[b]
  \centering
  \includegraphics[width=0.9\linewidth]{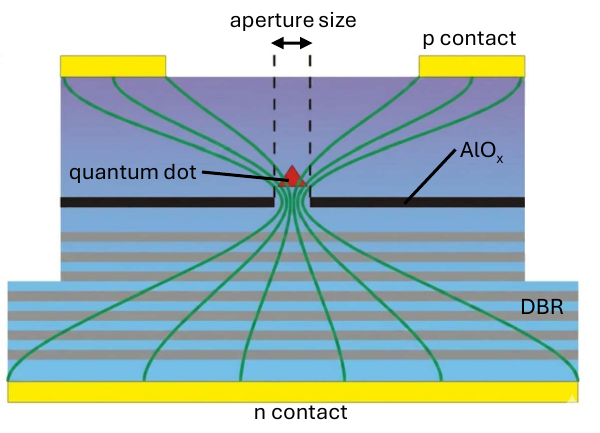}
  \vspace{-0cm}
  \caption{Cross section of a device. The oxide aperture of 0.2 - 0.4\,$\upmu$m provides self-alignment of the QD with respect to the vertical current path (green lines). Reproduced from Unrau\,\emph{et al.}, Appl. Phys. Lett. \textbf{101}, 211119 (2012)\,\cite{Unrau2012}, with the permission of AIP Publishing.}
  \label{fig:UnrauStructure}
  %\vspace{-0.7cm}
\end{figure}
In 2012, Unrau\,\emph{et al.}\,\cite{Unrau2012} aimed to realize a single-photon source by using site-controlled QDs that are perfectly aligned with the electrical injection path. This approach employs the strain field of a buried current-confining oxide aperture to force QD nucleation at a predefined site. It simultaneously defines the position of the dot and the vertical current path through the device, ensuring optimum charge carrier injection. Unlike other surface patterning techniques, this method embeds QDs in a defect-free environment, minimizing dephasing. %The device was fabricated by MOVPE. A 20-period n-doped AlGaAs/GaAs DBR and a 120\,nm thick AlAs stressor layer were grown at the bottom. Circular mesas were etched, and the AlAs layer was selectively oxidized to form sub-$\upmu$m apertures.
During the growth of the InGaAs QD layer, the tensile surface strain within the aperture region reduced the lattice mismatch, enhancing dot nucleation directly above the aperture. %Finally, the structure was completed by undoped GaAs and p-doped contact layers. Mesa diameters were subsequently reduced to remove parasitic dots at the edges.
The device is depicted in \hyperref[fig:UnrauStructure]{Fig.\,\ref*{fig:UnrauStructure}}. The fabrication process ensures efficient carrier injection without the need for sub-micron scale lithography or complex external alignment as the QD is automatically self-aligned to the electrical injection point. It enabled a purity of $g^{(2)}(0)=0.05$ with resolution-limited linewidths down to 25\,$\upmu$eV, and the identification of neutral, charged excitons, and biexciton.

More recently, single-photon emitting diodes have also been realized harnessing in situ lithography to isolate a single QD. Sartison \emph{et al.}\,\cite{Sartison2019} managed to preselect an InP QD via spatially resolved electroluminescence. The first lithography step was performed while observing the electroluminescence of the QDs cooled down at cryogenic temperature. %was used to create a structure %(with 50\,nm accuracy)
%around the selected dot,
This enabled the fabrication of an oxide aperture of 8\,$\upmu$m aligned to the location of a single QD, restraining the conductive area of the layer such that the chosen dot could be electrically addressed. The isolated dot was electrically driven at a repetition rate of 200\,MHz and yielded a raw second-order correlation of $g^{(2)}(0) = 0.42\pm0.02$, background corrected to $g^{(2)}(0) = 0.23\pm0.05$. The limiting factor for purity was identified as re-excitation caused by the electrical pulse length being comparable to the radiative lifetime of the QD.

\subsection{Resonant tunneling injection}
From the first realizations of electrically driven single-photon sources including current-confining apertures, it was demonstrated that low current operation enables to enhance dot isolation and suppress the emission of light from higher-energy wetting layer levels\,\cite{Scholz2007}.
In fact, a method allowing to isolate the emission of a single QD among a dense ensemble is to perform resonant tunneling injection (RTI) of charge carriers. When resonantly injected, carriers tunnel through the potential barrier from the doped contacts to the dot, as shown in \hyperref[fig:PNjunctions]{Fig.\,\ref*{fig:PNjunctions}}\textcolor{blue}{(c)}. The tunneling is conditional on the alignment between the energy level of the dot with the energy of the carriers coming from the electrical contacts. This strict condition can be used to excite a single QD among an ensemble, as they often have different emission energies. Interestingly, independent resonant tunneling injection of electrons and holes was already at the heart of the 2000 foundational proposal\,\cite{Benson2000} and those before. It was the subject of subsequent experimental tests and theoretical modeling\,\cite{Kiesslich2003}, which showed that the resonant tunneling conditions for electrons and holes in a p-i-n junction effectively happen at different bias, and can thus be controlled independently. The remaining part of this section is dedicated to experimental realizations of resonant tunneling of carriers in photon sources based on QDs embedded in p-i-n junctions.

%\begin{figure}[b]
%  \centering
%\includegraphics[width=0.9\linewidth]{Figures/RTI_uni_bi_Principle.pdf}
%  \caption{\textbf{Principle of resonant tunneling injection of carriers in a QD embedded in a p-i-n junction. (a)} Bipolar resonant tunneling: both the electron and hole tunnel directly from the contacts into the dot when the Fermi levels are aligned to the dot energy levels. \textbf{(b)} Unipolar tunneling: only one type of carrier is resonantly aligned and tunnels directly into the dot. In this example, the holes tunnel into the wetting layer before to relax into the dot.}
%  \label{fig:RTI}
  %\vspace{-0.7cm}
%\end{figure}
In 2006, Turyanska \emph{et al.}\ reported sharp electroluminescence (EL) lines from individual QDs within large ensembles utilizing %bias-tunable
resonant tunneling of electrons and holes from doped GaAs contact layers into the QDs\,\cite{Turyanska2006}. This technique allowed for the excitation of a small number of dots (estimated to 3) out of an ensemble of $10^7$-$10^8$ emitters, exclusively by tuning of the voltage $V$. The device was a standard GaAs p-i-n structure with InAs QDs in the intrinsic region, where two thin AlAs layers were added on both sides of the dots. The larger band gap of AlAs with respect to GaAs prevented charges from flowing into the wetting layer, thus forming a ``double barrier resonant tunneling structure'' where carriers enter the dots via tunneling through the AlAs layers. %placed closer to the p-doped side than the n-doped side. Two thin AlAs barriers %(2.9\,nm thick), 
%located asymmetrically in the intrinsic region  on both sides of the dots, form a ``double barrier resonant tunneling structure''. 
% NICO:
%The researchers evidenced that the energy difference $\Delta E$ between the excitation energy $eV$ and the emitted photon energy $h\nu$ reached less than 1\,meV, which is smaller than the thermal energy (10\,K), confirming the bipolar (electrons and holes) resonant tunneling injection without intermediate energy relaxation.
% MAX:
%To confirm that carriers are populating the dot through tunneling and not via intermediate relaxation levels, the researchers compared the energy of the collected photons ($h\nu$) with the energy provided by the voltage source ($eV$). As long as their energy difference $\Delta E$ remained below the thermal energy of the system ($k_B T$ at 10\,K), no additional interactions with phonons would have allowed populating of the dot. Increasing the QD density from $10^{10}$\,cm$^{-2}$ to $10^{11}$\,cm$^{-2}$ increased $\Delta E$, highlighting the importance of a sufficient distance between the dots. 
% MIX:
The device was operated in bipolar resonant tunneling regime, where both electrons and holes tunnel directly into the dot levels without intermediate energy relaxation via higher energy levels. The energy difference $\Delta E$ between the collected photons ($h\nu$) and the energy provided by the voltage source ($eV$) to the electron was brought below the thermal energy, $\Delta E<k_B T\approx1$\,meV, %at 10\,K 
a signature of the alignment of the energy of the carriers with the dot energy levels as illustrated in \hyperref[fig:PNjunctions]{Fig.\,\ref*{fig:PNjunctions}}\textcolor{blue}{(c)}. %no additional interactions with phonons would have allowed populating of the dot. 
Increasing the QD density from $10^{10}$\,cm$^{-2}$ to $10^{11}$\,cm$^{-2}$ increased $\Delta E$ to more than 100\,meV, highlighting the importance of a sufficient distance between the dots for the low energy loss regime.

Four years later, the same research group studied the spatial and spectral emission properties in a resonant tunneling injection device, in a paper by Baumgartner\,\emph{et al.}\,\cite{Baumgartner2010}. Again, their device was a GaAs p-i-n structure containing a layer of InAs QDs. %closer from the p-doped than n-doped region.
The authors analyzed the electroluminescence while gradually decreasing the bias below the flat-band threshold. They observed, as in the 2006 study, that the emission evolves into a series of sharp EL lines with linewidths of approximately 150\,$\upmu$eV. In addition, the spatial map of the maximum EL intensity showed that the light breaks up into bright emission spots. These spots exhibited unique spectral fingerprints consisting of a small number of sharp lines. One of them contained only one spectral line and was identified as emission from a single QD. The peak intensity of single EL lines have distinct resonances as a function of bias, proving that carriers are injected from the contact layers into discrete excited states of the dot. Unlike the 2006 study, where the carriers were resonantly injected into the ground states of the dot, it was shown that the carriers relax from the dot excited states to ground state before recombination.
The study tracked the shift of individual EL lines with bias, confirming they are subject to the Stark effect. By doing that, the researchers discovered that the emission energy of some dots remained constant over specific bias ranges. They attributed this to an imbalance in electron and hole tunneling, which causes a charge buildup in the QD layer that screens the local electric field. The relatively large width of the bias resonances (>10\,mV) was uncovered to be a result of Coulomb interactions between the charged QD, neighbor dots, and the Fermi seas of the contacts. The research found that at the low biases needed for single-dot emission, the current is five orders of magnitude smaller than the flat-band threshold. Under these low-current conditions, most neighboring dots are empty, which reduces the dephasing caused by Coulomb interactions between active dots and their neighbors.
\begin{figure}[t]
  \centering
\includegraphics[width=0.9\linewidth]{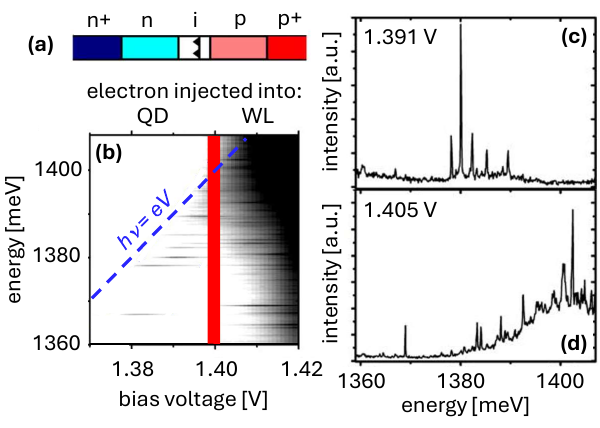}
  \vspace{-0cm}
  \caption{\textbf{Single photon source with resonant tunneling injection of electrons. (a)} Structure of the device. \textbf{(b)} EL spectra (10\,K) as a function of bias. The blue dashed line is the energy conservation boundary. The red line is the onset of electron tunneling into the wetting layer (WL) as the bias is increased. \textbf{(c)} EL spectrum with resonant injection of electrons. \textbf{(d)} EL spectrum with both electrons and holes tunneling into the wetting layer. Reproduced from Conterio\,\emph{et al.}, Appl. Phys. Lett. \textbf{103}, 162108 (2013)\,\cite{Conterio2013}, with the permission of AIP Publishing.}
  \label{fig:ConterioStructure}
  %\vspace{-0.7cm}
\end{figure}

After these works on tunneling-based selective excitation, in 2013, Conterio\,\emph{et al.}\ demonstrated single-photon emission from a device harnessing resonant tunneling injection\,\cite{Conterio2013}. In the study, GaAs p-i-n structures containing a layer of InGaAs QDs are used, see \hyperref[fig:ConterioStructure]{Fig.\,\ref*{fig:ConterioStructure}}\textcolor{blue}{(a)}. Measurements of EL spectra while decreasing the bias voltage, see \hyperref[fig:ConterioStructure]{Fig.\,\ref*{fig:ConterioStructure}}\,\textcolor{blue}{(b-d)}, allowed to identify resonant tunneling windows. Here, the electrons tunnel resonantly into the dot, while the holes are injected into the wetting layer before relaxing into the dot, which is referred to as unipolar tunneling. This is consistent with the energy relaxation highlighted by the blue dashed line in \hyperref[fig:ConterioStructure]{Fig.\,\ref*{fig:ConterioStructure}}\textcolor{blue}{(b)}: the energy of the emitted photons, $h\nu$, is smaller than the potential electric energy provided by the bias, $eV$. The researchers showed that the background light was sufficiently suppressed for antibunched emission to be observed without any spectral filtering. In addition, Conterio\,\emph{et al.}\ established a record spectral purity for resonant-electrically driven sources, with the demonstration of a $20\pm0.4\,\upmu$eV linewidth. Because a Gaussian decay was observed, the authors concluded that the narrow linewidth was not limited by the radiative lifetime.
They attributed the decoherence to three factors: trapped non-resonant holes causing electrostatic fluctuations, charge fluctuations from nearby highly doped regions, and acoustic phonon interactions (supported by a linewidth broadening that increased respectively as the highly doped regions were moved closer to the QD layer, as well as when the temperature was increased from 7.7 K to 30 K). Notably, the linewidth increased linearly with temperature, extrapolating to a nonzero temperature-independent offset. At 7.7\,K, this offset dominated over the linear phonon-attributed term. Combined with the observed Gaussian decay of the emission, this indicates that the measured linewidth was due to slow charge fluctuations (inhomogeneous broadening) rather than fast dephasing, for which only the phonon-linked term is a plausible candidate. This distinction matters for the eventual indistinguishability of the device, since inhomogeneous broadening inflates the measured linewidth without necessarily indicating an equally short intrinsic single-photon coherence time. The device yielded raw measurements of single-photon purity: $g^{(2)}(0) = 0.39$ without any spectral filtering, and $g^{(2)}(0) = 0.21$ by adding a filter, which was exclusively limited by the response time of the detectors. Indeed, these measurements are respectively consistent with $g^{(2)}(0) = 0.19$ and $g^{(2)}(0) = 0$ for an instantaneous detector response.
\begin{table}[t]
    \centering
    %\vspace{0.3cm}
\caption{Approaches to isolate QDs in electrical photon sources. Resonant tunneling injection (RTI); current-confining oxide aperture, aperture with self-alignment of the QD, aperture fabricated in situ above a selected dot. In an ensemble with surface dot density $\sigma$, the emission is exclusive to a number of isolated dot(s) $n$.}

\begin{tabular}{@{}lcccc@{}}
        %\toprule
Study (year) & $\sigma$\,[cm$^{-2}$] & Solution & $n$ \\ \midrule
Turyanska (2006)\,\cite{Turyanska2006} & $10^{11}$ & RTI &  $3$ \\ 
Ellis (2006)\,\cite{Ellis2006} & ``Low'' & aperture & $1$ \\ 
Baumgartner (2010)\,\cite{Baumgartner2010} & $10^{10}$ & RTI & 1 \\ 
Unrau (2012)\,\cite{Unrau2012} & $10^{8}$ & aperture + self-align& 1 \\
Conterio (2013)\,\cite{Conterio2013} & --  & RTI & 1 \\
Sartison (2019)\,\cite{Sartison2019} & --  & in situ lithography & 1 \\
\bottomrule
\end{tabular}
\label{tab:isolation_summary}
\end{table}
\hyperref[tab:isolation_summary]{Table\,\ref*{tab:isolation_summary}} summarizes the methods utilized for dot isolation in electrical photon sources.

\FloatBarrier
\section{Wavelength}
\label{sect:wavelength}

Standard telecommunication optical fibers are the backbone of the modern global communications network as they feature extremely low losses at wavelengths near 1550\,nm\,\cite{Miya1979, Sato2024} (called the telecom C-band). Therefore, long-distance quantum communication and distributed quantum technologies benefit from single photons at these wavelengths. In the previous sections, we considered devices % based on II-V compounds
emitting photons below 1000\,nm. In this section, we cover efforts to push the wavelength higher, and offer tunability.

Increasing the wavelength of electrically driven photon sources is notably challenged by the free-carrier absorption in p-type doped layers that severely limits the Purcell factor and extraction efficiency\,\cite{Blokhin2021}. %Advanced growth techniques and materials have been used to this end. 
In order to push electrically driven QDs closer to telecommunication requirements, Ward\,\emph{et al.}\,\cite{Ward2007} used the device depicted in \hyperref[fig:Ward2007Structure]{Fig.\,\ref*{fig:Ward2007Structure}} to target 1.3\,$\upmu$m (telecom O-band). To shift the emission wavelength up to the telecom wavelengths, large InAs dots were grown thanks to slower molecular beam epitaxy (MBE) growth rate (down to $10^{-2}$ monolayer per second), and were then capped with a strain-relaxing layer (InGaAs), ultimately reaching the telecom O-band.  
%the InAs dots were grown differently. Molecular beam epitaxy was performed at a significantly reduced rate of $10^{-2}$ monolayer per second, to favor the formation of larger dots required for telecommunication wavelengths. This was followed by a capping of the dots with a %5\,nm thick 
%InGaAs 
%strain-relaxing layer %. The layer reduced the lattice strain on the InAs dots, 
%which lowered the energy of the electronic transitions in the dots, shifting the electroluminescence to the 1.3\,$\upmu$m range. % There are more details here, such as bimodal distribution. To include? Also, should we give proportions in alloys formulas?
The authors observed clear electroluminescence emission lines with a radiative decay time estimated to 1\,ns. The intensity of the dominant emission line exhibited a nearly linear dependence on the injection current, suggesting it originated from a neutral or charged single exciton. In addition, time-varying Stark shifts were proposed to reduce timing jitter: by applying a negative voltage pulse shortly after the excitation pulse, the researchers were able to truncate the emission tail and optimize the source for standard 2\,ns detector gate widths (see Bennett \emph{et al.} (Ref.\,\onlinecite{Bennett2008}) in \hyperref[sect:indistinguishability]{Section \ref*{sect:indistinguishability}} for more details). The study verified the single-photon nature of the emission through second-order correlation measurements that yielded $g^{(2)}(0) = 0.28 \pm 0.01$ and 0.19 after correcting for detector dark counts. % They also said that we can further eliminate multiphoton emission caused by carrier re-excitation during finite-length electrical pulses, thereby relaxing excitation requirements for future distributed quantum information systems (this actually costs brightness).

In 2008, Miyazawa\,\emph{et al.}\,\cite{Miyazawa2008} aimed to achieve the first experimental realization of an electrically driven single-photon source operating at the 1.55\,$\upmu$m telecommunication C-band, what had been previously accomplished through optical excitation. This architecture incorporated a layer of self-assembled InAs QDs embedded within an InGaAsP host material in a p-i-n diode structure. This specific material system was selected as the reduced lattice mismatch between the dots and the substrate lowers the strain energy\,\cite{Frechengues1999}, thereby shifting the emission into the high-transmittance window of standard optical fibers. %Mesas of width 600\,nm and length 3\,$\upmu$m were fabricated using wet etching to limit the number of injected dots. 
Under the injection of 80\,ps electrical pulses, the device exhibited a discrete electroluminescence line at a wavelength of 1551.2\,nm. Time-resolved measurements indicated a radiative decay time of 1.59\,ns. The authors reported $g^{(2)}(0) = 0.36$ after correcting for background noise and dark counts. We note that a similar material system was harnessed by Müller\,\emph{et al.}\,\cite{Muller2018} to reach emission in the telecom C-band, in addition to high temperature operation and entanglement generation (see \hyperref[sect:temperature]{Sections \ref*{sect:temperature}} and \hyperref[sect:entanglement]{\ref*{sect:entanglement}}).

In addition to the desire for longer wavelengths, wavelength tunability of the photon sources is a crucial feature for two-photon interference from independent sources. Indeed, inhomogeneous broadening slightly shifts the central wavelength of the photons, which must be compensated via external tuning to recover indistinguishability in frequency. In 2013, a collaboration from Germany and Austria combined electrical triggering of single photons with a precise wavelength-tuning mechanism\,\cite{Zhang2013}. The study used InGaAs QDs embedded within a GaAs p-i-n nanomembrane bonded onto a piezoelectric crystal. Applying a variable voltage to this crystal generated strain fields, transferred to the dots, in turn shifting their emission energy. Electrical population of the dots was done via usual above-band injection with voltage pulses, with an excitation repetition rate of up to 0.8\,GHz. The device demonstrated a tunability of ~4.8\,meV (from approximately 885 to 888\,nm), and the measured $g^{(2)}(0)$ stayed between 0.10 and 0.16 across the tuning range. In addition, similarly to the data shown in \hyperref[fig:Hargart2013]{Fig.\,\ref*{fig:Hargart2013}}, reducing the DC bias was associated with an exciton decay reduction from 950 to 540\,ps.

Petruzzella \emph{et al.}\,\cite{Petruzzella2017} demonstrated an electrically pumped single-photon source operating near telecommunication wavelength (1225\,nm) by embedding InAs QDs in a photonic crystal cavity, an ideal framework for further coupling of the photons to on-chip waveguides. The device, exclusively operated in DC mode, featured two independent p-i-n diodes, one for lateral carrier injection into the QDs, and a second one to shift the wavelength of the cavity modes. Applying a voltage to the tuning diode produces an electrostatic force between the two parallel semiconductor membranes that form the cavity. Consequently, the distance between the slabs varies and the evanescent coupling between the optical modes of the individual slabs is modified, which results in mode shifting. This enabled the demonstration of on-demand Purcell enhancement, with a reversible electromechanical tuning range of more than 15.4\,nm, offering a promising method for the correction of energy mismatches between emitters and cavities while keeping electrical contacts available for carrier injection. In addition, the study evidenced Stark shifts in the emission wavelength of the QDs depending on the injection diode voltage, as well as thermal shifts from the current-induced heating of the device. The device yielded a second-order correlation measurement of $g^{(2)}(0) = 0.11$.

For optically driven devices, telecom-wavelength sources demonstrate a distinct performance advantage, with reported interference visibilities exceeding 90\,\% in the telecom C-band\,\cite{Nico2026}. Regarding wavelength tunability, optically triggered sources benefit from electric field engineering deployed exclusively for Stark shift tuning. This approach preserves the coherence and performance of the source\,\cite{Somaschi2016}, enabling high-visibility interference between remote quantum dots\,\cite{Zhai2022}.

\section{Temperature}
\label{sect:temperature}

%High-temperature operation is desirable for practical applications, as it relaxes the complexity and operational requirements of cryogenic cooling systems. Conventional QD single-photon sources typically operate at cryogenic temperatures around 4\,K. Although closed-cycle cryocoolers that do not require a continuous supply of liquid helium are now widely used, such systems can still require relatively large cooling equipment. In contrast, operation at higher temperatures may reduce the requirements for cryogenic cooling and enable simpler and more compact cooling approaches such as liquid-nitrogen or thermoelectric cooling. However, increasing the operating temperature immediately reveals physical limitations. Thermal escape of carriers from QDs reduces carrier confinement and emission efficiency, while thermally activated background emission degrades single-photon purity. In addition, increased phonon population enhances phonon-induced dephasing and spectral linewidth broadening, potentially reducing photon indistinguishability. %These temperature-dependent effects are closely related to the performance metrics discussed in the Efficiency, Indistinguishability, and Quantum Dot Isolation sections.
To achieve high single-photon purity and indistinguishability, QD single-photon sources are conventionally operated at temperatures close to 4\,K. As the operating temperature increases, fundamental physical limitations immediately emerge. The thermal escape of carriers from QDs reduces overall emission efficiency, while thermally activated background emission degrades single-photon purity. Furthermore, an increased phonon population accelerates dephasing, which broadens the spectral linewidth and severely compromises photon indistinguishability. Despite these physical challenges, achieving high-temperature operation remains desirable for practical quantum applications. Transitioning away from bulky closed-cycle helium cryocoolers to simpler, more compact liquid-nitrogen or thermoelectric cooling systems would reduce complexity, footprint, and power requirements of the system. Consequently, experimental techniques to achieve single-photon emission from QDs at elevated temperatures have been investigated.

A first effort in that direction was reported in a study by Reischle\,\emph{et al.}\,\cite{Reischle2008}, conducted with the primary aim of demonstrating a stable %, epitaxially grown, 
electrically pumped epitaxially grown single-photon emitter that could operate at elevated temperatures up to 80\,K, thereby allowing for the use of liquid nitrogen cooling. %The device structure consisted of a n-doped GaAs buffer, followed by n-doped GaInP and AlInP layers, and a 50 nm intrinsic AlGaInP barrier. The QDs were formed by depositing two monolayers of InP onto a 10\,nm intrinsic AlGaInP layer, and were subsequently capped with additional layers of intrinsic AlGaInP, p-doped AlInP, GaInP, and a GaAs contact layer. Aluminum was intentionally added to the barrier material surrounding the dots to provide a high carrier confinement potential of up to 300 meV, for maintaining dot quality and preventing carrier escape at higher temperatures.
To isolate single InP %/AlGaInP 
QDs, the researchers employed a nano-aperture shadow mask method, which involved spin-coating %460\,nm diameter polystyrene nanospheres onto the sample, followed by the deposition of a 50\,nm SiO$_{2}$ layer and a 40\,nm chromium layer. 
%polystyrene 
nanospheres onto the sample, mask deposition and lift-off %After a lift-off process to remove the nanospheres, the 
resulting in apertures allowing for the selective electrical excitation of individual dots. With this technique, the study successfully demonstrated electrically pumped single-photon emission at 670\,nm operating up to 80\,K. Note that the wavelength was chosen to match the maximum detection efficiency. The authors highlighted that the purity stayed constant as the temperature increased, with reported $g^{(2)}(0)$ values of 0.41 (4\,K) and 0.43 (80\,K), estimated to 0.04 and 0.03 respectively after correction for limited temporal resolution and background light. The researchers proposed that further temperature increase could be achieved by using oxide apertures to better confine the current path and minimize background luminescence, potentially enabling future devices to operate with thermoelectric cooling.

Until now, the reviewed devices were based on III-V compounds, but here we note that sources based on II-VI QDs were investigated in the aim of pushing the operation temperature close to ambient conditions\,\cite{Quitsch2014}. CdSe/ZnSSe QDs were grown on an n-doped GaAs substrate, and the dots were sandwiched between large-bandgap MgS layers to enhance confinement and reduce thermal escape. The top p-contact layer contained small apertures to filter the light spatially. This study demonstrated antibunching with a raw measurement of $g^{(2)}(0)=0.28\pm0.20$ at 200\,K. The researchers estimated that the actual temperature was 250\,K due to local current heating, illustrating the potential of semiconductor QDs for single-photon source independent of cryogenic cooling.

Ten years after Miyazawa\,\emph{et al.}\ reported telecommunication wavelength emission at 8\,K, Müller\,\emph{et al.}\,\cite{Muller2018} demonstrated 1.55\,$\upmu$m electrically triggered single photon emission at temperatures up to 93\,K, harnessing %MOVPE-grown 
InAs/InP QDs, suitable to generate light at these wavelengths. %An %20-repeat 
%n-doped bottom DBR and a %3-repeat 
%p-doped top DBR were grown to create an asymmetric 2-$\lambda$ cavity. A $\frac{3}{4}\lambda$ 
An intrinsic InP layer was grown in a p-i-n structure between two DBRs, followed by the deposition of metallic indium droplets (see \hyperref[sect:entanglement]{Section \ref*{sect:entanglement}}), which were crystallized and overgrown with InP. %The mesas were wet-etched to reach the n-doped layer, and electrical contacts %(AuGeNi for n-type and Cr/Au for p-type)
%were applied to form the diode. 
The researchers achieved a single-photon purity of $g^{(2)}(0)=0.11\pm 0.02$.

Deshpande \emph{et al.}\ demonstrated room-temperature electrically pumped single-photon emission at 630\,nm using an InGaN/GaN QD integrated into a p-i-n diode\,\cite{Deshpande2014}. Under CW electrical bias at room temperature, the emitter exhibited a raw autocorrelation value of $g^{(2)}(0) = 0.32$, which reduced to $0.29$ after background subtraction. The diode was also driven under high-frequency electrical pulses (200\,ps pulse width at a 200\,MHz repetition rate), yielding $g^{(2)}(0) = 0.37 \pm 0.11$ alongside a fast exciton recombination lifetime of $1.3$\,ns. Phonon-induced thermal interactions caused the single-dot electroluminescence linewidth to broaden significantly from 6\,meV at 20\,K to 22\,meV at 280\,K, confirming temperature-induced spectral broadening %and resultant state overlap 
as primary physical constraints on room-temperature single-photon purity. %Tis study marked a major technological breakthrough as one of the first demonstrations of an electrically driven semiconductor quantum dot operating at room temperature, bypassing the strict cryogenic requirements of traditional III-V single-photon diodes while utilizing standard, scalable planar growth templates.

%demonstrated electrically pumped single-photon emission from a single InGaN/GaN QD at room temperature, with \(g^{(2)}(0)=0.32\), reduced to 0.29 after background correction\,\cite{Deshpande2014}. However, the emission linewidth increased from approximately 6 meV at 20\,K to 22\,meV at room temperature. This result highlights temperature-induced spectral broadening as an important limitation for room-temperature single-photon emission.

We note that unconventional mechanisms based on carrier tunneling but diverging from the usual p-i-n structure were proposed to increase the operating temperature up to 300\,K, e.g. using colloidal QDs in insulating %poly(methyl methacrylate) 
layers\,\cite{Lin2017} or injected through metal-oxide-semiconductor (MOS) capacitors and carbon nanotube contacts\,\cite{Wang2023}. These approaches allow to reach purities above 90\,\% with room-temperature operation, but suffer from stability (blinking fluorescence) and yield issues\,\cite{Ye2023}. Colloidal quantum dots are also leading the best performing sources with similar purities on the side of optically pumped dots\,\cite{Zhu2022}.
Epitaxial QDs, in contrast, are part of a stable inorganic crystal lattice\,\cite{Buckley2012}, and the seamless integration of p-i-n junctions with existing LED manufacturing processes currently keeps them the most promising for future applications.

\FloatBarrier
\section{Entanglement}
\label{sect:entanglement}

\subsection{Entangled photon pairs from quantum dots} 
%INTRO ABOUT ENTANGLEMENT
The deterministic generation of entangled photon pairs is a foundational requirement for the advancement of quantum technologies. In the domain of secure quantum communication, these are essential for entanglement-based quantum key distribution protocols that rely on non-local correlations\,\cite{Ursin2007}. Furthermore, these sources are critical for the realization of quantum repeaters, which are necessary to overcome exponential photon loss and decoherence in long-distance fiber networks via entanglement swapping\,\cite{Briegel1998,Azuma2023}. Beyond communication, high-fidelity entangled pairs serve as resource states for measurement-based quantum computing architectures, where algorithms are executed via a measurement performed on a highly entangled, multi-photon cluster state\,\cite{Raussendorf2003}.

%HOW ENTANGLEMENT IS DONE IN QDS, and WHAT IS FSS
\begin{figure}[b]
  \centering
\includegraphics[width=0.9\linewidth]{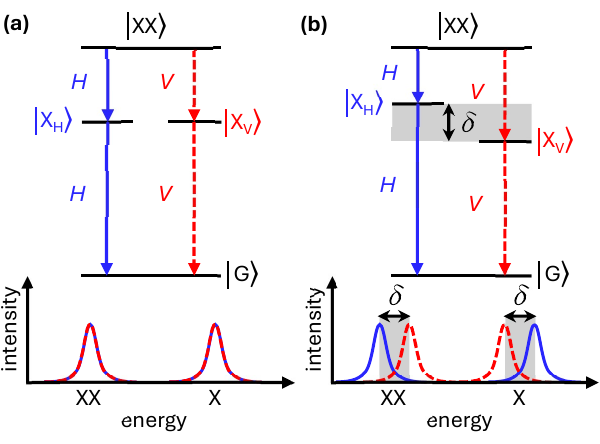}
  \vspace{-0cm}
  \caption{\textbf{Biexciton cascade: the decay from the biexciton $\ket{\rm{XX}}$ to the exciton $\ket{\rm{X}}$ emits one photon (XX), followed by a second photon (X) emitted by the decay from the exciton $\ket{\rm{X}}$ to the ground state $\ket{\rm{G}}$. (a)} Zero fine-structure splitting. The paths are indistinguishable. \textbf{(b)} The fine-structure splitting $\delta$ lifts the degeneracy of the exciton states and restores the which-path information in the measured spectrum.}
  \label{fig:biexciton}
  %\vspace{-0.7cm}
\end{figure}
Epitaxial semiconductor QDs are highly effective at producing entangled states via the biexciton-exciton radiative cascade. When a QD captures two electron-hole pairs, it forms a biexciton state. Due to Pauli exclusion, the two electrons and two holes occupy the lowest energy levels with opposite spin, resulting in spin-singlet states. % S = 0
The cascade sequentially emits two photons: first by decaying to an intermediate exciton state, and then to the ground state, see \hyperref[fig:biexciton]{Fig.\,\ref*{fig:biexciton}}\textcolor{blue}{(a)}. 
Because there are two distinct radiative paths dictated by the spin projection of the intermediate exciton ($+1$ or $-1$), two orthogonally polarized photon pairs can be emitted. For perfectly symmetric dots, these two states decay by emitting circularly polarized photons $\sigma^+$ and $\sigma^-$, along two energetically degenerate paths. In real dots, asymmetry mixes the two spin states into linear combinations $\ket{\rm{X}_H}$ and $\ket{\rm{X}_V}$, which instead couple to linearly polarized light along two orthogonal crystal axes. The degeneracy is then lifted by an energy difference $\delta$ between $\ket{\rm{X}_H}$ and $\ket{\rm{X}_V}$, a phenomenon called fine-structure splitting (FSS)\,\cite{Huber2018}. When $\delta$ is small compared to the linewidth, the superposition of these paths produces a polarization entangled two-photon state known as a Bell state\,\cite{Ward2014}, typically expressed in the linear polarization basis ($H$, $V$) as
\begin{equation}
|\Psi_{\rm{B}}\rangle = \frac{1}{\sqrt{2}}\left(\ket{H_{\rm{X}} H_{\rm{XX}}} + e^{i\delta t/\hbar}\ket{V_{\rm{X}} V_{\rm{XX}}}\right).
\label{eq:BellState}
\end{equation}
If the FSS becomes larger than the radiative linewidth of the photons, the two decay paths start to become spectrally distinguishable, as depicted in the bottom of \hyperref[fig:biexciton]{Fig.\,\ref*{fig:biexciton}}\textcolor{blue}{(b)}. In that case, the Bell state varies in time\,\cite{Stevenson2008}, and its fidelity to a perfect Bell state $F$ decreases. Ideally, entanglement should persist during the whole photon wavepacket time envelope $T_1$. \hyperref[eq:BellState]{Eq.\,(\ref*{eq:BellState})} oscillates with a period of $\approx$1\,ns for $\delta=4\,\upmu$eV. Thus, unless Purcell enhancement is used to shorten $T_1$, which also shortens $T_2$ and increases the spectral linewidth, FSS of the order of $1$\,$\upmu$eV and lower are required for robust entanglement. 

As mentioned above, the main cause for non-zero FSS is a broken structural symmetry of the QD which leads to an energy splitting of the intermediate exciton states. In the standard Stranski-Krastanov growth mode, QDs form as a result of strain relaxation in a mismatched material layer, which often results in asymmetric structures, causing large and random $\delta$ values (typically a few tens of microelectronvolts for InAs/GaAs dots\,\cite{Ma2026}, with lower predicted values if the substrate is switched to InP\,\cite{He2008}) making most of the dots unsuitable for the generation of entangled pairs.

\subsection{Electrically driven sources of entangled photons}
The first electrically driven source of entangled photon pairs was reported by Salter \emph{et al.}\ in 2010\,\cite{Salter2010}. InAs QDs were embedded within a p-i-n junction to trigger the biexciton-exciton radiative cascade via electrical injection. The device was fabricated by molecular beam epitaxy, featuring a DBR microcavity, and a thick intrinsic layer %(400\,nm) 
to prevent electrons to tunnel into the dot during the biexciton decay. %An Al mask with $2\,\upmu$m-diameter apertures 
An apertured aluminum mask was placed on top of the device to isolate the emission from individual QDs. The researchers were able to identify a dot with $\delta=0.46\pm0.10\,\upmu$eV, helped by the fact that dots emitting around 1.4\,eV ($\approx886$\,nm) have a lower average FSS\,\cite{Young2005}. The device successfully generated polarization-entangled photons under both DC and 80-MHz repetition rate AC operation. In continuous mode, the entanglement fidelity reached $0.707 \pm 0.023$. The AC fidelity (increased with respect to DC as the re-excitation is minimized) was $0.785 \pm 0.022$, and pushed to $0.826 \pm 0.027$ by utilizing a narrow 0.1\,ns temporal gate, selecting only the photon pairs where the exciton decayed very quickly after the biexciton to ensure the spin precession remained small. The device was used to violate Bell's inequality with a parameter $S = 2.22\pm0.12$, exceeding the $S = 2$ classical limit.

\begin{figure}[t]
  \centering
\includegraphics[width=0.9\linewidth]{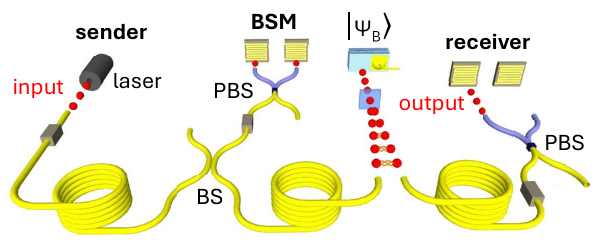}
  \vspace{-0cm}
  \caption{Teleportation of the polarization state of the input photon onto the photon sent to receiver. The electrically driven source of entangled photons emits two-photon states $\Psi_{\rm B}$. One photon is measured in a Bell-state measurement (BSM) together with an input photon from the laser. The second photon of the pair is transmitted to the receiver. PBS: polarizing beam splitter. Adapted from Varnava\,\emph{et al.}, npj
Quantum Inf. \textbf{2}, 16006 (2016)\,\cite{Varnava2016}. Copyright 2016, Authors. Distributed under a \href{https://creativecommons.org/licenses/by/4.0/}{CC BY license}.}
  \label{fig:BSM}
  %\vspace{-0.7cm}
\end{figure}

The same group showed two years later that these electrically generated entangled photons are also indistinguishable\,\cite{Stevenson2012}. Two-photon interference between photons emitted from subsequent decay cycles of the same QD yielded a visibility of $0.60\pm0.05$. This result suggested the possibility to create larger multipartite entangled states, and the operation of quantum repeaters. In addition, the entanglement fidelity and repetition rate were increased to $0.87 \pm 0.01$ and 476\,MHz respectively. Note that as the focus was put on long coherence times, the FSS was slightly higher ($\delta=2.0\pm0.2\,\upmu$eV) than in the 2010 study. This corresponds to an evolution of the entangled state \hyperref[eq:BellState]{Eq.\,(\ref*{eq:BellState})} with a period of approximately 2.1\,ns, which stayed longer than the coherence times (186 and 129\,ps for biexciton and exciton respectively) and well manageable with their temporal detection resolution of 140\,ps, for which $g^{(2)}(0) \approx 0$. The following year, the research group demonstrated the performance of their device in a quantum teleportation protocol\,\cite{Stevenson2013}. It was used as a source of entangled ancilla photons for the teleportation of the polarization state of photons emitted by a laser onto photons of the entangled pair emitted by the QD source, with a teleportation fidelity of $0.767 \pm 0.012$ in DC regime, measured on six states distributed over the Bloch sphere. The photons at the receiver side exhibited sub-Poissonian statistics with $g^{(2)}(0) = 0.257 \pm 0.001$, a required feature for the number-splitting attack immunity of the transmitted qubits in secured communication\,\cite{Brassard2000}. % Should we explain more about teleportation, BSM, etc.? Maybe no...
Three years later, the experiment was extended to a large-scale, real-world quantum network experiment\,\cite{Varnava2016} with the realization of a quantum relay over 1\,km of optical fiber, see \hyperref[fig:BSM]{Fig.\,\ref*{fig:BSM}}. The researchers demonstrated electrically triggered teleportation at a clock frequency of 203\,MHz. This time, the mask with apertures was not needed as the dot density was reduced, and collection in a single-mode fiber was sufficient to isolate a single dot. The second-order correlation for coincident exciton (X) photons was $g^{(2)}(0) = 0.046 \pm 0.008$, and the average teleportation fidelity was pushed to $0.90 \pm 0.03$, measured on the teleportation of randomized qubit sequences.

These first works relied on the challenging identification of a QD with low FSS among a large ensemble, where typically only 1 out of 100 dots has a sufficiently low FSS. Zhang \emph{et al.}\,\cite{Zhang2015} proposed an alternative solution to bypass that constraint. Self-assembled InGaAs QDs embedded in a GaAs p-i-n membrane were integrated onto a piezoelectric crystal (similar to Ref.\,\onlinecite{Zhang2013}) capable of delivering giant, well-defined anisotropic strain fields. By applying an external electric field to the actuator, the FSS of any given dot could be tuned to near-zero without interfering with the electrical injection process. This tuning technique brought the fraction of usable dots for entanglement generation to 30\,\%, increasing the yield by a factor of 30 with respect to previous studies. Natural FSS values of about $30\,\upmu$eV were reduced to a minimum of $0.30\pm0.25\,\upmu$eV owing to this active tuning method, yielding an entanglement fidelity $F=0.83\pm0.05$ and a Bell parameter $S=2.23\pm0.21$, with a repetition rate of 400\,MHz.

Researchers at the Tyndall National Institute in Ireland studied the growth of pyramidal QDs along the (111) GaAs crystallographic orientation, as it theoretically ensures high structural symmetry\,\cite{Juska2013}. In a paper by Chung \emph{et al.}\,\cite{Chung2016}, they developed the fabrication process of self-aligned electrical injection structures for these QDs.
First, upside-down pyramid-shaped holes were etched into the surface of a GaAs sample. Metalorganic vapour phase epitaxy (MOVPE) was used to grow InGaAs QDs inside p-i-n layers together with self-aligned AlGaAs nanowires on this patterned substrate. A %silicon nitride 
shield layer is applied, and contact points are created right above the wire on top of each dot via tilted metal deposition and plasma etching, harnessing the pyramidal shapes. The base of the pyramids was finally back-etched to enhance light extraction. The study demonstrated promising results for scalability, such as the simultaneous operation of more than a thousand of these all-electrical sources, and an average FSS of $\delta=2.9 \pm 1.8\,\upmu$eV on 94 devices without any external tuning. The minimum measured FSS was only $\delta=0.2\pm0.2\,\upmu$eV. The entanglement fidelity reached $F=0.73\pm0.06$ in DC operation, and up to $F=0.881\pm0.042$ under 63\,MHz AC excitation with a 0.1\,ns temporal gate. The experiment also provided violations of Bell's inequality.

A technique called \emph{droplet epitaxy} was developed as a method to decouple the final geometry of the QD from the strain-induced relaxation mechanisms during the growth\,\cite{SkibaSzymanska2017}. This method, based on atoms clustering into naturally symmetric metallic droplets on the surface, provides high symmetry to the final dot shape. In addition to the generation of 1.55\,$\upmu$m single photons at 93\,K, Müller\,\emph{et al.}\,\cite{Muller2018} demonstrated the emission of entangled photon pairs from their electrically driven InAs/InP QDs, which were grown by droplet epitaxy based on MOVPE. %, an alternative technique to MBE which is preferred for industrial production.
The researchers measured an FSS $\delta=17.7 \pm 0.02\,\upmu$eV, together with an entanglement fidelity $F=87\pm4\,\%$. To achieve this, the FSS was measured via variations in emission energy as a function of the detected linear polarization, and the fidelity was measured with respect to the ideal time-evolving Bell state of \hyperref[eq:BellState]{Eq.\,(\ref*{eq:BellState})}. This experiment distinguished between the phase rotation of the quantum state caused by FSS and the actual decay of quantum correlations, demonstrating that the FSS does not necessarily destroy entanglement but rather causes the state to precess in time. %other studies used heavy postselection for photons with delay zero! a static measurement would show the fidelity oscillating fast and dropping below the classical limit 0.5 in a few hundred picoseconds as the state precessed. By using the evolving basis (red curve  Figure 2e), they proved that the photons were still entangled, just rotated.

Finally, a work by Ha \emph{et al.}\,\cite{Ha2019} combined droplet epitaxy and growth on a GaAs\,(111) substrate for a demonstration of electrically triggered generation of entangled photon pairs. This time, gallium droplets were formed, resulting in GaAs QDs %of 40\,nm diameter and a 1\,nm height emitting near 780\,nm,
with clear X and XX emission lines at temperatures as high as 70\,K. The researchers measured an entanglement fidelity $F=71.6\pm1.5\,\%$ while integrating coincidences over a relatively long 0.9\,ns time window.

\begin{table}[t]
    \centering
    %\vspace{0.3cm}
\caption{Entanglement fidelities obtained by generation of polarization-entangled pairs from electrically driven biexciton cascade in QDs. Last row: comparative performance among optically driven counterparts.}
    \begin{tabular}{@{}lcccc@{}}
        %\toprule
Study (year) & $F$ [\%] & Solution & FSS\,[$\upmu$eV] \\ \midrule
Salter (2010)\,\cite{Salter2010} & $82.6$ & manual selection & $0.46$ \\ %eva!
Stevenson (2012)\,\cite{Stevenson2012} & $87$ & manual selection & $2$ \\ 
Zhang (2015)\,\cite{Zhang2015} & $83$ & strain tuning & $0.3$ \\ 
Chung (2016)\,\cite{Chung2016} & $88$ & pyramidal (111) & $0.2$ \\
Müller (2018)\,\cite{Muller2018} & $87$\textsuperscript{*}  & droplet epitaxy & $17.7$\\
Ha (2019)\,\cite{Ha2019} & $71.6$  &  droplet epitaxy & ``vanishing''\\
\midrule
Schimpf (2021)\,\cite{Schimpf2021} & $98.7$  & droplet etching & $0.39$ \\
\bottomrule
\end{tabular}
\flushleft
\footnotesize{\textsuperscript{*} Measured against a time-evolving ideal Bell state.} \\
\label{tab:entanglement_summary}
\end{table}
In a broader scope, beyond the direct electrical injection of carriers into the emitting QDs, different techniques were harnessed to aim at low FSS and high entanglement fidelity. By triggering the dot optically via a first electrically driven QD source\,\cite{Lee2017}, the emitting dot can be integrated in a diode used for reducing the FSS via the quantum confined Stark effect\,\cite{Xiang2020}. The FSS can be actively reduced by applying a magnetic field\,\cite{Stevenson2006} and by optical Stark tuning\,\cite{Muller2009}. Purcell broadening also serves to limit the impact of the FSS by restoring the spectral overlap between the two paths, thus erasing the energy information that destroys entanglement. However, as the enhancement should cover both biexciton and exciton emissions which are typically separated by a few millielectronvolts, a single cavity mode should be broad enough, with a limited Q-factor. To circumvent this limitation, structures such as double-micropillars have been tested\,\cite{Dousse2010}. Thermal annealing has been shown to reduce the FSS\,\cite{Young2005}, as well as growing dots within tapered nanowires\,\cite{Versteegh2014}. We direct the interested reader to the review by Orieux \emph{et al.}\,\cite{Orieux2017} for an overview of generation of entangled photon pairs with semiconductor devices. Looking at the state-of-the-art performance, entanglement fidelities as high as $F=98.7\pm0.8\,\%$ were measured in a 1\,ns time bin, with resonant optical excitation and fabrication via \emph{droplet etching}, a growing technique where metallic droplets are used to etch nanoholes in the semiconductor layer, which are then filled with the dot material, providing high structural symmetry\,\cite{Schimpf2021}. In terms of entangled photon pairs, all-electrical sources currently follow optically driven sources with a gap in fidelity of about 10\,\%, as summarized in \hyperref[tab:entanglement_summary]{Table\,\ref*{tab:entanglement_summary}}.

\FloatBarrier
\section{Comparative Analysis and Outlook}
\label{sect:discussion}

\newcommand{\purity}[1]{%
  \fpeval{(100*(1 - #1))}%
  %\pgfmathresult
}

\begin{table*}[t]
    \centering
    \vspace{0.3cm}
    \caption{Experimental performance metrics of single-photon sources based on electrically driven QDs in p-i-n junctions. Unless specified, raw data is reported. The last two rows provide representative benchmarks from state-of-the-art optically driven quantum-dot sources. The results from Ref.\,\onlinecite{Loredo2026} have been obtained from different QDs (named QD1 and QD2, corresponding to sources S1 and S3 in the original paper, respectively).}
    \begin{tabular}{@{}lccccccc@{}}
        %\toprule
        Study (Year) & Dot & Wavelength\,[nm] & Temperature\,[K] & Drive [MHz] & Purity [\%] & Efficiency [\%] & Indistinguishability\,[\%] \\ \midrule
        Yuan (2002)\,\cite{Yuan2002}   & InAs  & 890  & 5 & 80  & \purity{0.11} & $\eta_{\rm{c}}=0.5$ & -- \\
        Bennett (2005)\,\cite{Bennett2005} & InAs  & 910  & 5  & DC  & \purity{0.44} & $\eta_{\rm{c}}>2.6\pm0.3$ & -- \\
        Turyanska (2006)\,\cite{Turyanska2006} & InAs & 950  & 10 & DC  & --   & -- & --   \\
        Ward (2007)\,\cite{Ward2007}   & InAs   & 1300 & 12 & 10  & \purity{0.28} & --  & -- \\
        Patel (2008)\,\cite{Patel2008}   & InGaAs   & 946 & 4  & DC & \purity{0}$^*$ & -- & $33\pm6$  \\
        Bennett (2008)\,\cite{Bennett2008}  & InGaAs & 943  & 4  & 505  & \purity{0.03}%\textsuperscript{a} 
        & -- & $60\pm4$ \\
        Miyazawa (2008)\,\cite{Miyazawa2008} & InAs & 1551 & 8  & 80  & \purity{0.36}$^*$ & --  & -- \\
        Reischle (2008)\,\cite{Reischle2008} & InP & 670  & 80 & DC  & \purity{0.43} & $\eta_{\rm{i}}\eta_{\rm{c}}=0.0018$ & -- \\
        Ellis (2008)\,\cite{Ellis2008Apr} & InAs & 935 & 48 &  500 & \purity{0.17} & $\eta_{\rm{SPS}}=14\pm1$ & -- \\
        Heindel (2010)\,\cite{Heindel2010} & InAs  & 930  & 32 & 220  & \purity{0.13} & $\eta_{\rm{SPS}}=34\pm7$ & -- \\
        Patel (2010)\,\cite{Patel2010}  & InGaAs  & 946  & 4  & 505  & \purity{0.25}%\textsuperscript{a} 
        & -- & --  \\
        Baumgartner (2010)\,\cite{Baumgartner2010} & InAs & 970 & 15 & DC & -- & -- & -- \\
        Stevenson (2012)\,\cite{Stevenson2012} & InAs & 889 & 5 & 476 & 5.9 & -- & $60\pm5$ \\
        Unrau (2012)\,\cite{Unrau2012} & InGaAs & 967 & 12.5 & DC & \purity{0.05} & -- & -- \\
        Hargart (2013)\,\cite{Hargart2013} & InP & 672  & 10 & 2000  & \purity{0.27} & -- & --  \\
        Deshpande (2013)\,\cite{Deshpande2013} & InGaN & 436  & 10 & DC & \purity{0.3}%\textsuperscript{b} 
        & -- & --\\
        Conterio (2013)\,\cite{Conterio2013} & InGaAs & 898  & 7.7 & DC & \purity{0.39}%\textsuperscript{b} 
        & -- & --\\
        Zhang (2013)\,\cite{Zhang2013} & InGaAs & 887  & 5 & 800  & \purity{0.1} & $\eta_{\rm{SPS}}=4.8$ & --  \\
        Quitsch (2014)\,\cite{Quitsch2014} & CdSe & 558  & 250 & DC & \purity{0.28} & -- & --  \\
        Deshpande (2014)\,\cite{Deshpande2014} & InGaN & 630  & 280 & 200 & \purity{0.37}%\textsuperscript{b} 
        & $\eta_{\rm{SPS}}=2$ & --\\
        Schlehahn (2016)\,\cite{Schlehahn2016} & InAs & 903 & 13 & 625  & \purity{0.076}& $\eta_{\rm{SPS}}=61\pm11$ & $41.1\pm9.5$ \\
        %Lin (2017)\,\cite{Lin2017}     & 620  & 293\textsuperscript{c}  & $< 0.05$\textsuperscript{b,\,c} & 8.0$^\dagger$  \\
        Varnava (2016)\,\cite{Varnava2016}  & InAs & 887 & 19.7 & 203  & \purity{0.046} & -- & -- \\
        Petruzzella (2017)\,\cite{Petruzzella2017}  & InAs & 1225 & 9 & DC  & \purity{0.11} & -- & -- \\ 
        Müller (2018)\,\cite{Muller2018}  & InAs & 1550 & 93.6 & DC  & \purity{0.11} & -- & -- \\
        Sartison (2019)\,\cite{Sartison2019}  & InP & 648 & 4 & 200  & \purity{0.426} & --% 3% deduced by benchmarking....
        & -- \\ 
        %Xiang (2020)\,\cite{Xiang2020}  & InAs & 1310 & 6 & DC  & \purity{0.08} & -- & -- \\ 
        Huang (2026)\,\cite{Huang2026}  & InAs & 887 & 5 & DC  & \purity{0.21} & -- & -- \\
        
        \midrule
        %Wang (2023)\,\cite{Wang2023}     & 620  & 293\textsuperscript{c}  & --   & --  \\
        Somaschi (2016)\,\cite{Somaschi2016}  & InGaAs & 925 & 4 & 82 & \purity{0.0028} & $\eta_{\rm{SPS}}=65\pm7$%UNPOLARIZED
        & $98.9\pm0.4$ \\
        Loredo (2026)\,\cite{Loredo2026}  & -- & 930 & 4 & 80 & \purity{0.0016} (QD2) & $\eta_{\rm{SPS}}=79$ (QD1) & $97.16\pm0.1$ (QD2) \\
        \bottomrule
    \end{tabular}
    \vspace{-0.1cm}
    \flushleft
    %\footnotesize{\textsuperscript{a} Using advanced electrical pulse shaping.} \\
    %\footnotesize{\textsuperscript{b} Without spectral filtering.} \\
    %\footnotesize{\textsuperscript{c} Colloidal QDs.} \\
    \footnotesize{$^*$ Corrected for experimental noise.}
    \\
    %\footnotesize{$^\dagger$ Collection and detection.}
    \label{tab:sps_comparison}
\end{table*}

% RECALL THE POSITION OF ALL-ELECTRICAL SOURCES COMPARED TO OPTICALLY TRIGGERED SOURCES
Since the seminal demonstrations of optically\,\cite{Michler2000} and electrically\,\cite{Yuan2002} triggered QDs for single-photon emission, a substantially higher volume of research has been invested in the former one, in contrast with the few tens of studies which demonstrated single-photon emission from electrically driven QDs.
%Consequently, 
Accordingly, resonant optical excitation is the current gold standard for on-demand generation of highly indistinguishable single photons from semiconductor QDs. 
\hyperref[tab:sps_comparison]{Table\,\ref*{tab:sps_comparison}} summarizes the principal figures of merit for the electrically driven quantum light sources mentioned throughout this review. The two last rows display current state-of-the-art devices based on optically addressed QDs reported in Refs.\,\onlinecite{Somaschi2016,Loredo2026}. % at the bottom of \hyperref[tab:sps_comparison]{Table\,\ref*{tab:sps_comparison}}.  %This is in line with the superiority of optical excitation, especially in photon indistinguishability, as well as the technical challenges inherent to electrical injection. 
Aside from the driving repetition rate, which can frequently be extended to higher values using electrical voltage pulse generators rather than pulsed optical pump lasers, optically triggered sources outperform their all-electrical counterparts across all performance metrics.
Achieving comparable metrics under purely electrical injection of QDs in p-i-n junctions would constitute a major advance for scalability, by eliminating the need for resonant laser excitation and extensive optical filtering. 
Existing experiments suggest that this objective is achievable, albeit experimentally demanding. This section comments on the remaining challenges and discusses favorable routes to turn %Owing to progress in semiconductor and QD engineering\,\cite{Huang2025}, 
electrically driven architectures into the leading platform for scalable photonic quantum technologies.

% FOLLOWING MY GENERAL COMMENTS (See title), I propose below another "structure": 
% Intro: outlook to make E sources as good as (better than) O ones. 
% Structure: combine good QDs+cavity with electrical injection (--> nanowire)
% Indistinguishability and dephasing (--> tunneling)
% 

The main operational principle and challenge for electrical injection is to provide a path for carriers to reach the QD, in a structure that benefits from high collection efficiency and Purcell enhancement. Different strategies have been presented above, in which dots are embedded in p-i-n junctions combined with standard microcavities and confining apertures. Carriers are injected from the electrodes through doped contacts, usually into the wetting layer levels, before reaching the dot (above-band injection) and forming an exciton. Recent progress builds on these principles while leveraging advanced systems, for instance 
% paper by Huang 2026
%We note that the integration of electrically driven QDs with advanced techniques and devices is subject to promising and active research. For instance, 
nanowire light-emitting diodes, known for their advantage over conventional LED architectures particularly in terms of brightness and coupling efficiency. The integration of QDs into these nanowire platforms\,\cite{Minot2007} has opened a path to electrically driven single-photon emission\,\cite{Deshpande2013}. Eventually, the implementation of a vertically emitting core-shell p-i-n nanowire structure harnessing a conductive transparent electrode material was reported by Huang\,\emph{et al.}%The device was fabricated in a bottom-up approach including the deterministic growth of a single QD within the intrinsic region of the nanowire
\,\cite{Huang2026}, achieving $g^{(2)}(0) = 0.21 \pm 0.12$ in DC operation with a competitive measured photon rate of 1\,MHz, and a simulated Purcell factor of 4.3. The inherent capability of nanowires to facilitate single-electron tunneling\,\cite{DeFranceschi2003} is particularly promising for future engineering of single-photon sources, as it can be combined with DBR fabrication to form a vertical micropillar, bypassing the need for lithography and etching\,\cite{Svendsen2012}.

% I WOULD SKIP THAT ENTIRE SECTION FOR NOW, KEEP IT MAYBE FOR LATER, OR FOR NEVER. 
% COMMENT ON ALL-ELECTRICAL SOURCES BASED ON OTHER EMITTERS THAN QDs
%Although semiconductor QDs constitute the most mature electrically driven platform, several alternative emitters have been investigated (often leveraging p-i-n structures), such as color centers in wide-bandgap semiconductors e.g. silicon carbide\,\cite{SiC_Lohrmann2015} or diamond\,\cite{Diamond_Mizuochi2012}. Also, 2D materials\,\cite{2D_Jae-Pil2021,Guo2023,hbn_Yu2025} and %single-walled 
%carbon nanotubes\,\cite{CarbonNano_Khasminskaya2016} can host electrically driven emitters. %\cite{Singh2026}.
%The reader is referred to the article of Boretti\,\emph{et al.}\,\cite{Boretti2015} which provides a comprehensive review of electrically driven photon sources based on different types of quantum emitters embedded in diodes structures. 
%In that context, semiconductor QDs retain a significant technological advantage. While electrical excitation has been demonstrated in these alternative systems, they often suffer from low emission rates and poor radiative efficiency. In contrast, electrically driven QDs leverage mature semiconductor nanofabrication techniques, they have the most advanced integration in photonic structures and and control for high-speed operation\,\cite{Boretti2015}.

%\subsection{Dephasing mitigation}

% INHERENT DEPHASING OF ELECTRICAL SOURCES, AND HOW TO INCREASE T2* AND REDUCE T1 tab:indistinguishability_summary
As evidenced in \hyperref[tab:sps_comparison]{Table \ref*{tab:sps_comparison}}, electrically driven QD-based single-photon sources consistently exhibit lower photon indistinguishability than their optically driven counterparts, making indistinguishability the key metric for which optical excitation maintains a clear advantage. %the random nature of electrical carrier transport and capture introduces time uncertainty, and
Indeed, flowing charges induce fluctuations in the electrostatic environment (charge noise) that broaden the emission spectrum. Methods used to hinder the impact of dephasing were presented in the previous sections. Temporal filtering and lifetime engineering can preferentially select photons weakly affected by decoherence processes. Also, Purcell enhancement reduces the radiative lifetime $T_1$, thereby increasing the ratio $T_2/2T_1$. On the other hand, dephasing can be reduced by lowering the injection current, and ultimately reach the ideal regime of one photon per electron. Among these techniques, Purcell enhancement and resonant tunneling injection represent natural ways to respectively reduce the radiative lifetime and dephasing\,\cite{Kitamura2026}. %increasing the achievable visibility.

%To illustrate the benefit of resonant tunneling of carriers on the indistinguishability from past results, one can consider the values reported by Conterio\,\emph{et al.}\,\cite{Conterio2013}, for which \hyperref[eq:coherence]{Eq.\,(\ref*{eq:coherence})} yields $V_{\rm{max}} = 7.5\%$, higher than the $3.75\%$ baseline visibility calculated for above-band schemes in similar materials\,\cite{Bennett2008}. However, the lineshape reported in Ref\,\onlinecite is Gaussian rather than Lorentzian, i.e. dominated by inhomogenous broadening effects (charge noise) so this maximum bound on visibility was This suggests that %even in the presence of substantial pure dephasing,

The benefit of resonant tunneling of carriers on indistinguishability is hinted by the results of Conterio \emph{et al.}\ (\hyperref[sect:QD_isolation]{Section \ref*{sect:QD_isolation}}). The specific unipolar (electron-only) tunneling scheme allowed a narrow linewidth, which was dominated by inhomogeneous broadening, attributed to non-resonant injection of holes via the wetting layer. This suggests that bipolar resonant tunneling injection, in which holes also tunnel directly into the dot, could suppress this source of charge noise and further improve photon indistinguishability from what unipolar resonant injection would achieve. From an energetic point of view, relaxation of carriers contributes to the difference $\Delta E$ between the electric potential energy provided by the bias and the energy of the emitted photon. From \hyperref[fig:ConterioStructure]{Fig.\,\ref*{fig:ConterioStructure}}\textcolor{blue}{(b)}, one can estimate $\Delta E_{\rm{}}\approx10$\,meV. In contrast, bipolar resonant tunneling injection schemes enable to reduce $\Delta E$ by a factor of 10, while above-band operation instead increases the value by more than one order of magnitude\,\cite{Turyanska2006,Baumgartner2010}. In summary, bipolar resonant tunneling injection of carriers is a challenge worth exploring, expected to minimize the charge noise and increase energy efficiency, which constitutes a promising avenue for further improvements.

The ideal single-photon diode would emit one photon per single electron injected by each voltage pulse, which requires a special attention to the injection efficiency $\eta_{\rm{inj}}$. In addition to charge noise mitigation, bipolar resonant tunneling injection reduces the timing jitter by bypassing the relaxation processes through higher-energy levels. However, the stochastic nature of tunneling itself introduces an inherent uncertainty in the time of emission of the photon, potentially reducing wavepacket overlap and indistinguishability. This issue demands tunneling barriers enabling fast tunneling rates, with increasing speed requirements at higher Purcell factors as the wavepacket shrinks. A careful optimization of the tunneling barrier is required, as shortening the distance between the dot and the contact layers tends to introduce charge noise. Further progress in that direction might circumvent the intrinsic lack of coherent electrical excitation schemes which hinders the electrical generation of indistinguishable photons\,\cite{Lin2019}. Integrating a quantum point contact to monitor the charge state of the quantum dot was proposed towards deterministic pumping\,\cite{Lanka2023}. In place of such considerations, the genuine suppression of the inherent time jitter would require the deterministic injection of the carriers into the QD. To that end, the integration of tunable-barrier single-electron pumps\,\cite{Giblin2012}, using surface acoustic waves\,\cite{Ford2017}, or other types of deterministic single-electron sources\,\cite{Pekola2013} might contribute to the realization of a groundbreaking all-electrical single-photon source. Also, harnessing \emph{levitons} (minimal-excitation single-electron wave packets generated by Lorentzian voltage pulses) could be a promising route toward this goal by providing picosecond-scale timing control, see Ref.\,\onlinecite{Edlbauer2022} and references therein. Utilizing QDs as highly efficient single-electron receivers for these electrical triggers could enable the realization of a deterministic and coherent tunneling injection device, paving the way for advanced quantum state engineering.

% ELECTRICAL TRIGGER => DIFFICULT TO STARKSHIFT
An additional challenge characteristic of electrical injection stems from device architecture. While electrical contacts in QD-based single-photon sources have traditionally been used for Stark tuning the zero-phonon line into resonance with the cavity mode, thereby enhancing the Purcell effect and reducing pure dephasing\,\cite{Senellart2017}, using these same electrodes for both carrier injection and tuning imposes severe operational constraints. Consequently, electrically driven sources that rely on precise bias voltages often necessitate alternative tuning mechanisms, such as strain or temperature control, to align the emission wavelength. Therefore, advancements in QD growth and precision wavelength control will particularly benefit electrically driven devices by ensuring the QD and cavity are natively matched without requiring external retuning. We also note that spin-injected diodes have been recently proposed as electrically driven sources of circularly polarized single photons, relaxing the need for external magnetic field usually needed for polarization control\,\cite{Wijesundara2026}. %Promising future directions include advanced device designs that combine pulsed electrical carrier injection with a simultaneous, continuous Stark-tuning electric field.

%pas top
%Another way to obtain photons with the desired wavelength that arises from past literature is dot selection via resonant tunneling. In a high density dot ensemble, with its characteristic energy distribution, a subset containing a variable amount of dots can be isolated with a current-confining oxide aperture. The conservation of energy in resonant tunneling allows to select a dot emitting at a desired target wavelength by applying the corresponding resonant bias voltage. This can be used to fabricate sources operating at the same exact wavelength.

% I WOULD SKIP THAT ENTIRE SECTION FOR NOW, KEEP IT MAYBE FOR LATER, OR FOR NEVER. 
% COMMENT ON ALL-ELECTRICAL SOURCES BASED ON OTHER EMITTERS THAN QDs
Finally, we note that although semiconductor QDs constitute the most mature electrically driven platform, several alternative emitters have been investigated (often leveraging p-i-n structures), such as color centers in wide-bandgap semiconductors e.g. silicon carbide\,\cite{SiC_Lohrmann2015} or diamond\,\cite{Diamond_Mizuochi2012}. Also, 2D materials\,\cite{2D_Jae-Pil2021,Guo2023,hbn_Yu2025} and %single-walled 
carbon nanotubes\,\cite{CarbonNano_Khasminskaya2016} can host electrically driven emitters\,\cite{Singh2026}. The reader is referred to Boretti\,\emph{et al.}\,\cite{Boretti2015} who provided a comprehensive review of electrically driven photon sources based on different types of quantum emitters embedded in diode structures. In that context, semiconductor QDs retain a significant technological advantage. While electrical excitation has been demonstrated in these alternative systems, they often suffer from low emission rates and poor radiative efficiency. In contrast, electrically driven QDs leverage mature semiconductor nanofabrication techniques, benefit from the most advanced integration in photonic structures and control for high-speed operation\,\cite{Boretti2015}.
\FloatBarrier
\newpage
\section{Conclusion}
\label{sect:conclusion}

% RTI for indistinguishability, CAVITIES for rate and indistinguishability, OXIDE APERTURES for dot isolation

Two decades ago, Bennett\,\emph{et al.}\,\cite{Bennett2006} outlined a foundational roadmap for advancing single-photon diodes by publishing a ``wish list'' of directions to be explored. In that list were mentioned the source efficiency, QD position control, wavelength tunability, telecommunication wavelength operation, resonant tunneling of carriers, high temperature operation, and indistinguishability.
In this review, we examine the progress achieved across these core fronts over the past two decades by covering the experimental implementations of all-electrical quantum light sources based on QDs embedded within diode architectures. Furthermore, we survey advances in the electrical generation of entangled photon pairs. This synthesis highlights a widening performance gap between optically and electrically excited sources that is particularly pronounced in photon indistinguishability.
To overcome this limitation, although the resonant tunneling of carriers was initially quoted as ``not essential'' by the previous review, it now interestingly appears as a promising way to mitigate the inherent charge noise in single-photon diodes and recover high indistinguishability. Revisiting early proposals emphasizes how this feature was conceptually present yet still experimentally underexplored until today. In this context, we discuss promising development pathways and design criteria for optimal device architectures.
Looking forward, ongoing progress in QD integration techniques and p-i-n junction fabrication\,\cite{Moody2022,Heindel2023} will be essential for advancing single-photon diodes. These developments are poised to drive the next generation of electrically operated sources toward the near-unity indistinguishability and high efficiency required for fault-tolerant photonic quantum computing.

\stoptoc
\section*{Acknowledgments}
We thank Dr.\ Wenbo Lin for insightful discussions and valuable feedback.
This work was supported by JST SPRING, Japan Grant Number JPMJSP2180.

%\section*{Author Declarations}
%\subsection*{Conflict of Interest}
%The authors have no conflicts to disclose.

%\section*{Author Contributions}
%\noindent\textbf{Nicolas Schwaller:} Conceptualization (lead); Investigation (lead); Visualization (lead); Writing – original draft (lead); Writing – review \& editing (lead).
%\textbf{Max Meunier:} Conceptualization (supporting); Investigation (supporting); Visualization (supporting); Writing – original draft (equal); Writing – review \& editing (equal).
%\textbf{Sahil D.\ Patel:} Writing – original draft (equal); Writing – review \& editing (equal).
%\textbf{Nicholas Lewis:} Writing – original draft (equal); Writing – review \& editing (equal).
%\textbf{Sean Doan:} Writing – original draft (equal); Writing – review \& editing (equal).
%\textbf{Tomohiro Kitamura:} Writing – original draft (equal); Writing – review \& editing (equal).
%\textbf{Christopher L. Smallwood:} Visualization (supporting); Writing – original draft (equal); Writing – review \& editing (equal).
%\textbf{Galan Moody:} Supervision (equal); Writing – review \& editing (supporting).
%\textbf{Shigeru Nakagawa:} Supervision (equal); Writing – review \& editing (supporting).

%\section*{Data Availability}
%Data sharing is not applicable to this article as no new data were created or analyzed in this study.

%\nocite{*}
\bibliography{bibliography}% Produces the bibliography via BibTeX.
\bibliographystyle{cite}
\end{document}